# Space-Wave-to-Surface-Wave Coupling for Conformal Wave Transport: Part II—Physical Realization and Experimental Validation

Shaofan Xu, *Graduate Student Member, IEEE*, Jordan Budhu, *Senior Member, IEEE*, Kelvin J. Nicholson, *Senior Member, IEEE*, and Clara McMullin

***Abstract*—A completely passive conformal metasurface capable of transporting an incident electromagnetic wave around the corner of a building is designed, fabricated, and experimentally validated. The metasurface captures an incident space wave on one face of the corner, converts it into a surface wave, guides it around the corner, and subsequently reradiates it as a space wave from the adjacent face. Unlike conventional electronically reconfigurable intelligent surfaces, the proposed metasurface requires no external power supply, biasing network, or control circuitry and can be installed on the corner of a building in the same way as a painting is hung on a wall. Furthermore, the exposed surface could be painted to resemble a billboard or other advertisement if the paint layer is included in the design of the unit cells. Building upon the theoretical framework developed in Part I, this paper addresses the challenges associated with the physical realization of conformal space-wave transporting metasurfaces. An improved integral-equation formulation and a constrained impedance synthesis procedure are presented, and the resulting spatially varying impedance sheet is realized using printed interdigital-capacitor unit cells. At 20 GHz, full-wave simulations of the printed metasurface demonstrate an output-window efficiency of 87.2% in the absence of material losses and 57.2% when dielectric and conductor losses are included. Quasi-monostatic radar cross section, bistatic transmission, and near-field measurements of fabricated prototypes confirm the intended wave transport mechanism. The measured efficiency reaches 54.2% over the central 100 mm and 40.6% over the full 150 mm height of the board at 19.94 GHz.**

## I. INTRODUCTION

The propagation of electromagnetic waves in urban environments is often obstructed by buildings and other electrically large structures, resulting in regions of diminished or altogether nonexistent wireless coverage. This problem becomes particularly pronounced at millimeter-wave frequencies, where the ability of electromagnetic waves to penetrate common building materials and diffract around electrically large obstacles is limited. Consequently, a receiver located just around the corner of a building from a transmitter may experience substantial attenuation despite the relatively short physical separation between the two. One possible solution to this problem is to modify the electromagnetic properties of the surrounding environment such that an alternate propagation path is established between the transmitter and receiver.

Manuscript received [date to be inserted]. This work was supported by the National Science Foundation under Grant 2247287.

*(Corresponding author: Shaofan Xu.)*

S. Xu and J. Budhu are with the Bradley Department of Electrical and Computer Engineering, Virginia Tech, Blacksburg, VA 24061 USA (e-mail: xusf@vt.edu; jbudhu@vt.edu).

K. J. Nicholson is with the Defence Science and Technology Group, Department of Defence, Australia (e-mail: kelvin.nicholson@defence.gov.au).

C. McMullin was with the Department of Physics, Virginia Tech, Blacksburg, VA 24061 USA, during this work.

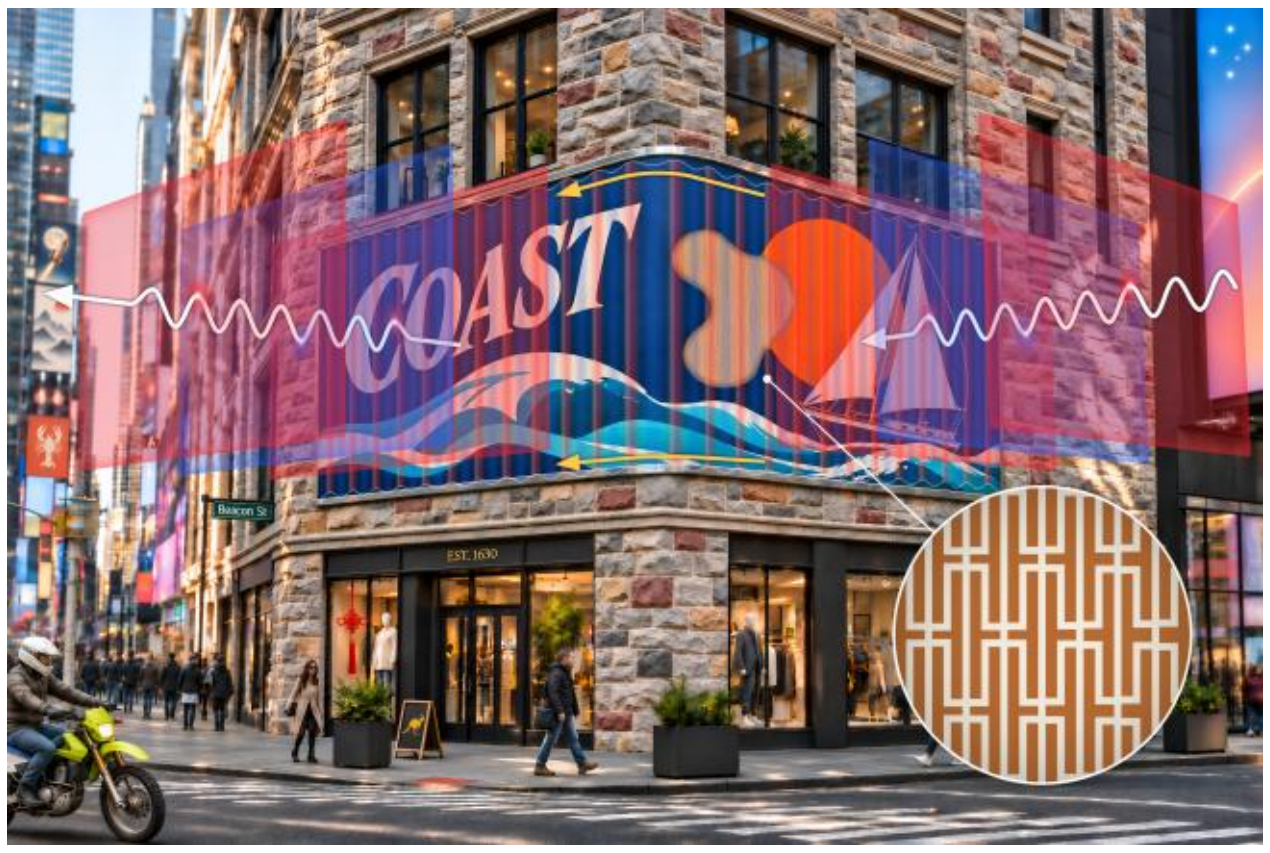

Fig. 1. Potential deployment scenario: the metasurface, painted as a commercial advertisement, wraps around the corner of a building. Red and blue: wavefronts of the incident and reradiated plane waves, and the surface wave guided around the corner. Inset: printed unit cells. Image generated using AI; see the Acknowledgment.

Toward this end, reconfigurable intelligent surfaces (RISs) have received considerable attention in recent years [1]–[4]. These surfaces typically consist of electrically small scattering elements loaded with electronically tunable components, such as PIN diodes or varactor diodes, which enable control over the local reflection coefficient of the surface. Through an appropriate spatial distribution of the reflection phase, an incident electromagnetic wave can be redirected toward a desired region of space. Although the individual scattering elements of an RIS may be passive at radio frequencies, electronic reconfiguration generally requires a power supply, biasing network, and control circuitry. The installation and maintenance of these supporting systems can complicate the deployment of electrically large surfaces on the exterior walls of existing buildings. In applications for which the locations of the transmitter and the desired coverage region are known a priori, the ability to dynamically reconfigure the surface may be unnecessary.

Consider, for example, the problem of establishing wireless coverage around the corner of a building, as illustrated in Fig. 1. An electromagnetic wave incident upon one face of the building is to be captured and subsequently radiated from an adjacent face that is shadowed from the incident wave. In this configuration, the receiving and radiating apertures are spatially separated, oriented in different directions, and may have no direct line of sight between them. Consequently, the problem requires a means of transporting electromagnetic power between the two apertures in addition to controlling the amplitude and phase of the reradiated field. A surface wave supported by a conformal metasurface provides a natural means of accomplishing this task.

The passive metasurface proposed here consists of a patterned metallic layer on a grounded dielectric substrate and requires no external power supply, biasing network, or control circuitry. Once designed for a prescribed illumination and coverage region, it could be hung on the corner of an existing building much like a painting on a wall. Its exposed faces could also be painted to resemble a billboard or an architectural feature of the building, as illustrated in Fig. 1, provided that the unit-cell design accounts for the paint layer.

The conversion of freely propagating space waves into surface waves using spatially modulated metasurfaces has been extensively investigated [5]–[11]. By introducing an appropriate spatial variation in the electromagnetic properties of a surface, the momentum mismatch between a propagating space wave and a bound surface wave can be overcome. The reciprocal process forms the basis of many modulated metasurface and leaky-wave antennas [12]–[14]. By combining these two processes, an incident space wave can be converted into a surface wave at one location on a metasurface and subsequently converted back into a space wave at another location. Several planar metasurface configurations have been proposed for the lateral displacement of electromagnetic beams or the reproduction of incident waves at spatially separated locations [15]–[17]. Extending this functionality to conformal geometries introduces the additional requirement that the surface wave negotiate changes in the local curvature of the supporting structure while maintaining the desired field transformation and minimizing undesired scattering. Printed metasurface cloaks, for example, have been shown to guide an incident plane wave around a circular conducting cylinder as a surface wave [18], [19]. For corners, previous work includes an analysis of the surface-wave coupling into the shadow region of an impedance wedge [20] and two designs with a bent guide between a receiving and a radiating section [21], [22]. These studies offer valuable insight into closely related aspects of surface-wave transport around corners. The present work takes a different approach: it synthesizes the sheet reactances over both arms and the bend jointly and validates the resulting printed metasurface through full-wave simulations and measurements of fabricated prototypes.

In Part I of this work [23], a technique was presented for the design of passive and lossless conformal metasurfaces capable of transporting electromagnetic waves between two spatially disconnected space-wave ports. The metasurface consisted of a single, spatially varying impedance sheet supported by a conformal grounded dielectric substrate. The desired incident and radiated fields were first prescribed over the respective input and output ports, and an initial complex-valued sheet impedance was obtained through the inversion of a set of coupled integral equations. Subsequently, the sheet reactances were optimized using the adjoint variable method to achieve the desired field transformation with a passive and lossless metasurface. Among the examples presented in Part I was a metasurface conformal to the corner of a building that captured an incident Gaussian beam on one arm of the corner and reradiated it from the orthogonal arm. Near-perfect wave transport was demonstrated numerically using a homogenized impedance-sheet model.

While the results of Part I established the feasibility of conformal space-wave transport, several challenges remain in translating the homogenized impedance-sheet design into a physical device. In particular, the strong surface-wave fields responsible for transporting power between the two apertures make the performance of the metasurface sensitive to small perturbations in the supporting dielectric geometry, the synthesized sheet reactance, and the losses associated with the constituent materials. Furthermore, a spatial distribution of sheet reactances obtained through numerical optimization must ultimately be realized by a finite collection of metallic scatterers whose dimensions, separation, and mutual coupling determine the electromagnetic response of the printed surface [24], [25]. A homogenized sheet that exhibits near-perfect wave transport does not necessarily retain this performance when realized using printed metallic unit cells.

In this paper, we present the design, physical realization, and experimental validation of a conformal space-wave transporting metasurface operating at 20 GHz. We first revisit the corner metasurface of Part I and examine the spatial spectra of the tangential fields to identify the surface waves responsible for transporting electromagnetic power around the corner. The integral-equation formulation is then modified to accommodate a dielectric substrate of constant normal thickness, and the self terms of the impedance matrix are evaluated using the complete Hankel function. A new impedance distribution is synthesized by selecting an appropriate initial average sheet reactance and constraining the variation in reactance between adjacent unit cells. The resulting homogenized impedance sheet is realized using an aperiodic arrangement of printed two-finger interdigital capacitors (IDCs), for which the finger overlap controls the local sheet reactance. The complete printed metasurface is subsequently analyzed using full-wave simulations to quantify the effects of discretization, dielectric loss, and conductor loss on the wave transport efficiency. Finally, two prototypes are fabricated and characterized through quasi-monostatic radar cross section (RCS), bistatic transmission, and near-field measurements.

The remainder of this paper is organized as follows. Section II revisits the homogenized corner metasurface of Part I and examines the surface-wave mechanism responsible for electromagnetic power transport. Section III presents the improved numerical model and the synthesis of a new homogenized impedance sheet suitable for physical realization. Section IV describes the design and characterization of the printed IDC unit cells, the realization of the complete metasurface, and the full-wave analysis of material losses. Section V presents the fabrication and experimental characterization of the prototypes. Finally, Section VI concludes the paper. Additional details concerning the parameterization of the conformal dielectric substrate and the evaluation of the self terms of the impedance matrix are provided in Appendices A and B, respectively.

## II. REVISITING THE HOMOGENIZED IMPEDANCE-SHEET CORNER DESIGN

The patterned metallic metasurface of this paper starts from the homogenized-sheet corner designed in Part I [23]. This corner is designed to couple an incident Gaussian beam into a surface wave without reflection, then guide the surface wave around the bend, and finally radiate it from the opposite arm of the corner. We first revisit this reference design and then examine the surface-wave mechanism that transports the power around the corner. Using the data of Part I, we recompute the optimized field, sheet impedance, and tangential surface-field spectra in Figs. 2–5 to examine this transport mechanism.

In the reference design, shown in Fig. 2, a spatially varying impedance sheet operating at 10 GHz ($\lambda_0 = 30$ mm) follows a superquadric contour with exponent $p = 10$ and semiaxes $a = b = 8\lambda_0$ and lies on a grounded dielectric substrate with relative permittivity $\varepsilon_r = 2.2$ and a thickness of 1.27 mm on the straight arms. Positions along the sheet are given by the contour parameter $u$, running from $u = \pi/2$ at the end of the horizontal input arm to $u = \pi$ at the end of the vertical output arm. A Gaussian beam with a waist radius of $\lambda_0$, centered at $x = -3.5\lambda_0$, illuminates the input arm at $y = 8\lambda_0$ along $-y$, and the prescribed radiated field in front of the output arm is a collimated beam. A method-of-moments (MoM) [26], [27] prescribed-field inversion gives a local complex sheet impedance with loss and gain, which adjoint-variable optimization converts to a nonlocal, purely reactive impedance. The plotted field is the real part of the optimized scattered electric field, normalized to the incident amplitude. Above the input arm, the scattered field is weak, indicating efficient coupling of the incident beam into the metasurface, whereas below it the scattered field cancels the incident beam in the shadow of the ground plane. The output beam leaves the output arm at $x = -8\lambda_0$ along the $-x$ direction over $\lambda_0 \le y \le 4\lambda_0$, with nearly planar phase fronts.

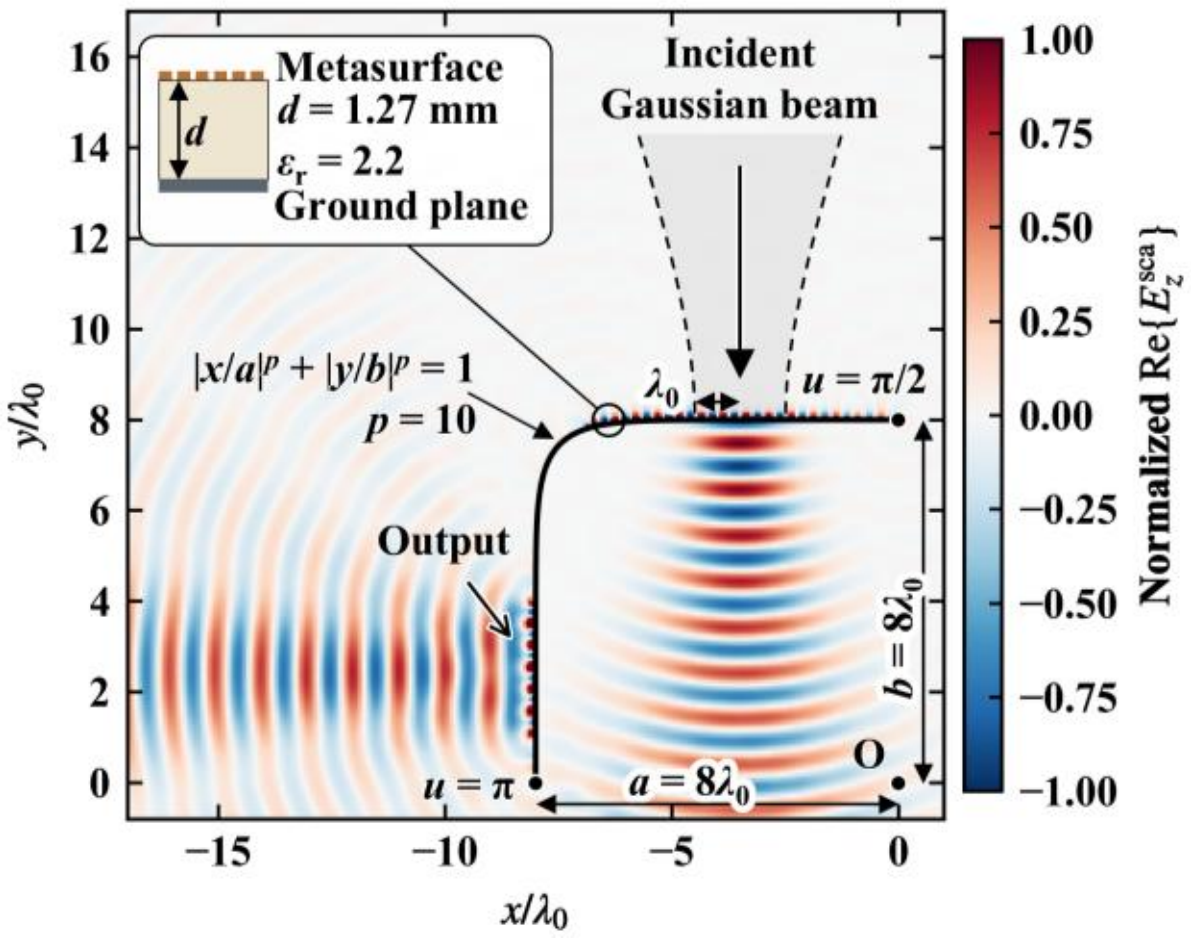

Fig. 2. Real part of the scattered electric field of the reference design of Part I, normalized to the incident amplitude. Shading: $1/e$ amplitude envelope of the incident Gaussian beam; O: contour center. Inset: layer stack (not to scale).

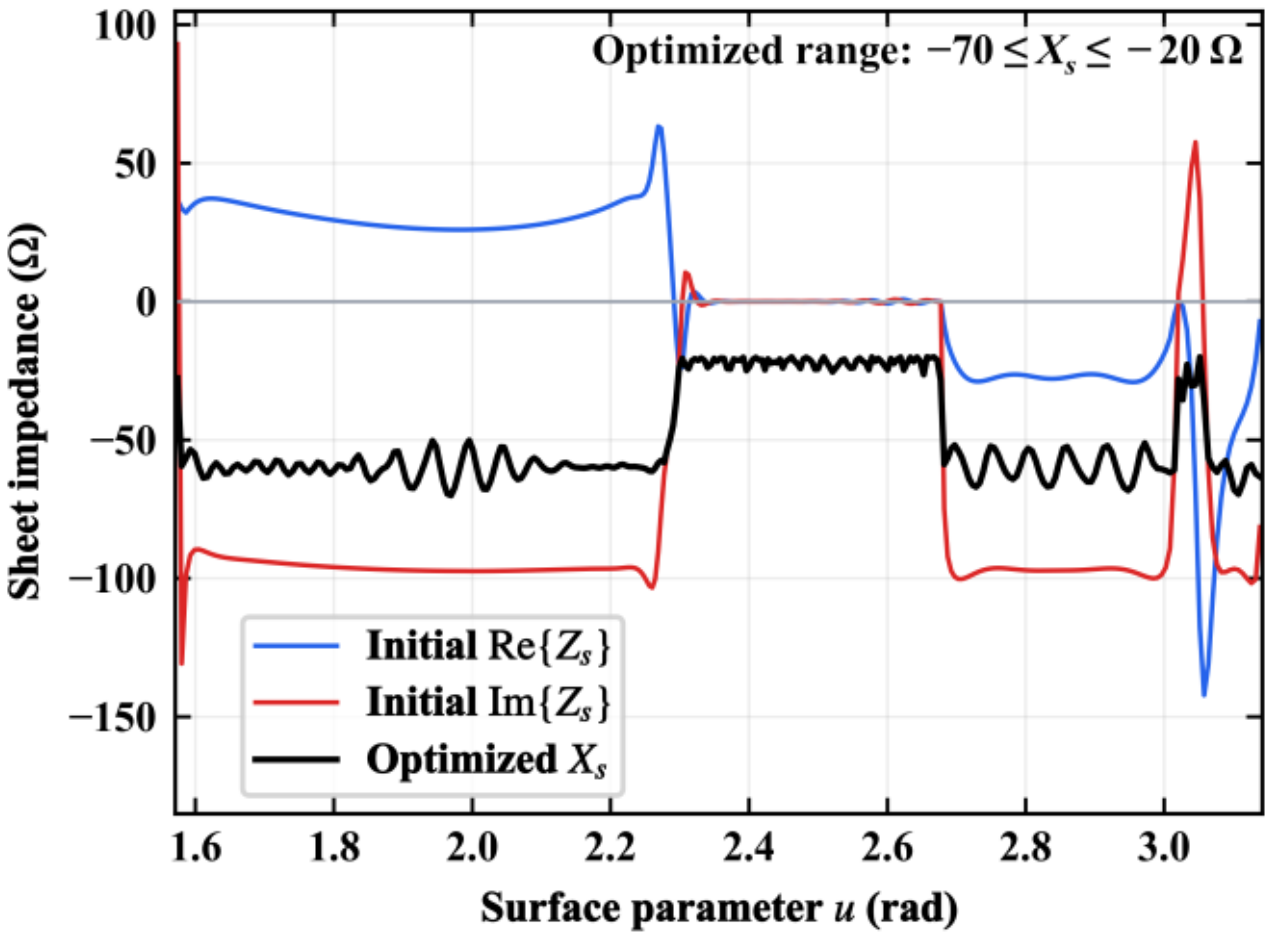

Fig. 3. Initial unconstrained complex sheet impedance and optimized passive, lossless reactance.

Fig. 3 shows the sheet impedance of this design before and after the optimization. The initial impedance has positive resistance over the input region, where it absorbs the incident beam, and negative resistance over the output region, where it supplies the output beam. Between them, the resistance is nearly zero. The optimized sheet is passive and lossless. Its impedance is $Z_s = jX_s$, where the sheet reactance satisfies $-70\ \Omega \le X_s \le -20\ \Omega$. The upper limit keeps the surface wavenumber below the stopband of the $\lambda_0/20$-wide unit cells of the reference design. The sheet impedance is about $-j60\ \Omega$ in both coupling regions and $-j20\ \Omega$ in the transport region. These abrupt changes of about 40 Ω make the reference design difficult to realize with printed cells, as discussed in Sections III-A and IV-A.

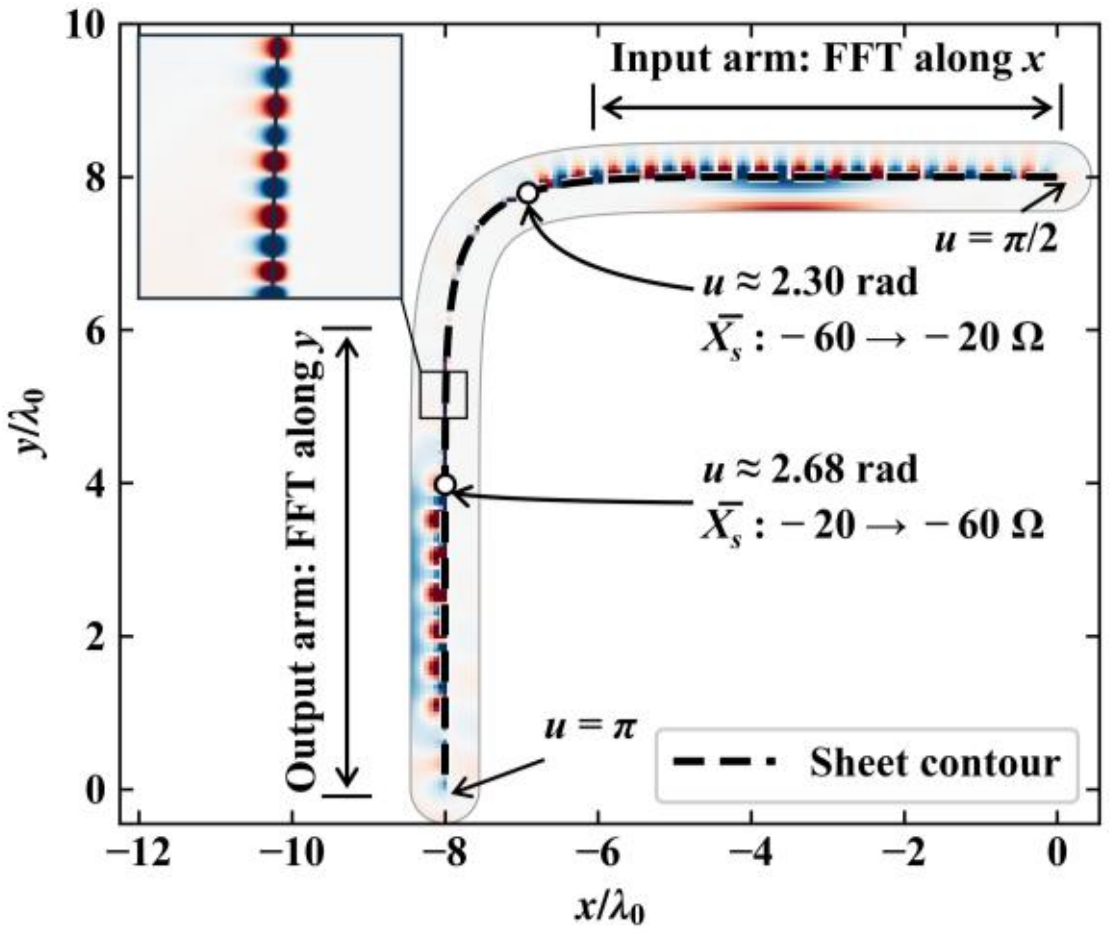

Fig. 4. Sampling regions of the spectra in Fig. 5 on the two straight arms; the curved corner is excluded. Inset: field on the upper output arm (box), recomputed on a $0.005\lambda_0$ grid; colors as in Fig. 2. FFT: fast Fourier transform.

The field pattern alone does not identify the transport mechanism, because guided waves, reflection, local scattering, or interference can produce similar patterns. The tangential spectra of the scattered surface field show more directly how the power is carried. To obtain these spectra, the complex scattered field is sampled on the straight parts of the sheet. The input (horizontal) arm is sampled from $x = -6.06\lambda_0$ to 0 at $y = 8\lambda_0$, and the output (vertical) arm from $y = 0$ to $6.06\lambda_0$ at $x = -8\lambda_0$, as shown in Fig. 4. The rounded corner in between is excluded, because along a curved path the tangential direction changes continuously and a single tangential wavenumber no longer identifies the direction of propagation. We use the $e^{j\omega t}$ time convention of Part I and define the transform from the space domain to the spectral domain along each arm as $F(k_t) = \int E(s)e^{jk_t s}ds$, where $s = x$ on the input arm and $s = y$ on the output arm, and $k_t$ is the tangential wavenumber. With this definition, negative wavenumbers correspond to propagation in the forward direction, i.e., along $-x$ toward the corner on the input arm and along $-y$ toward the output end on the output arm.

The magnitude spectra $|F(k_t)|$ of the two arms are shown in Fig. 5, each normalized to its own peak. Both arms carry a dominant forward surface wave together with a weaker backward one. On the input arm, the dominant peaks lie at $k_x = -2.03k_0$ and $+2.03k_0$, with normalized amplitudes of 1 and 0.71, where $k_0 = 2\pi/\lambda_0$ is the free-space wavenumber. On the output arm, the dominant peaks at $k_y = -2.08k_0$ and $+2.08k_0$ have amplitudes of 1 and 0.62; further peaks at $-8.12k_0$ and $+8.34k_0$ reach 0.34 and 0.22. Inside the light cone ($|k_t| < k_0$), the output arm also has a peak at $k_y = 0$ (amplitude 0.22), corresponding to the output beam radiated along $-x$. On the input arm, the light-cone content stays below 0.01, consistent with the weak scattered field above the arm in Fig. 2. The peaks near $\pm 2k_0$ and $\pm 8k_0$ correspond to surface waves supported by the sheet reactances shown in Fig. 3 for the coupling and transport regions, respectively. As shown in Part I, a smaller magnitude of the capacitive sheet reactance gives a larger propagation constant $\beta$ and a more tightly bound surface wave.

The reference design was verified in Part I by full-wave simulations of a homogenized impedance sheet, and the analysis above shows how its surface waves carry the incident power around the corner. Part I did not address the realization with printed cells, fabrication, or experimental validation. The following sections pursue an experimental realization and analyze the design changes that it requires and their effect on the performance.

## III. IMPROVED MODEL AND PROPOSED HOMOGENIZED-SHEET DESIGN

In this section, we highlight some issues preventing the realization and modify the model of the reference design to design and optimize a new homogenized impedance sheet which is easier to realize. Four areas of the reference design change for the current realization: the substrate geometry, the self terms of the impedance matrix, the illumination, and the reactance profile.

### *A. Modifications to the Reference Design*

*1) Constant-Thickness Substrate*: In the reference design, the dielectric layers and the ground plane are generated by scaling the sheet contour toward the origin. The ground plane is obtained by multiplying the sheet contour by $1 - d/a$. On the straight arms this places the ground plane at the distance $d$ below the sheet, equal to the substrate thickness. In the bend the substrate becomes thicker because the tangent to the contour lies farther from the origin. At the apex it is $2^{1/2-1/p} \approx 1.32$ times as thick as on the arms, or 1.68 mm for the 1.27 mm board, whereas a printed board has a constant thickness along the contour, as compared in Fig. 6.

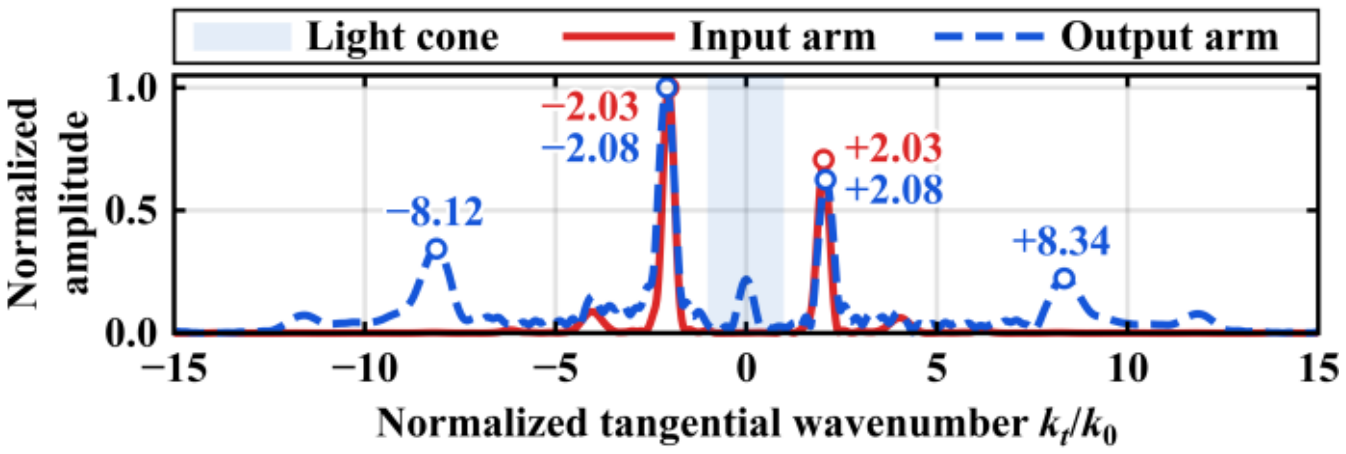

Fig. 5. Straight-arm scattered-field spectra of the optimized reference design in Fig. 2. A Hann window is applied; each arm is normalized to its peak.

We therefore give the substrate of the model a constant thickness $d$ along the normal. The outer face of the substrate, which carries the impedance sheet, is still the superquadric contour

$$\left|\frac{x}{a}\right|^p + \left|\frac{y}{b}\right|^p = 1, \qquad x \leq 0 \leq y. \tag{1}$$

The inner face, carrying the ground plane, is no longer obtained by scaling this contour by the factor $1 - d/a$. Instead, every point $\boldsymbol{r}_0$ of the outer face is shifted by the same distance $d$ along its local unit normal $\hat{\boldsymbol{n}}$,

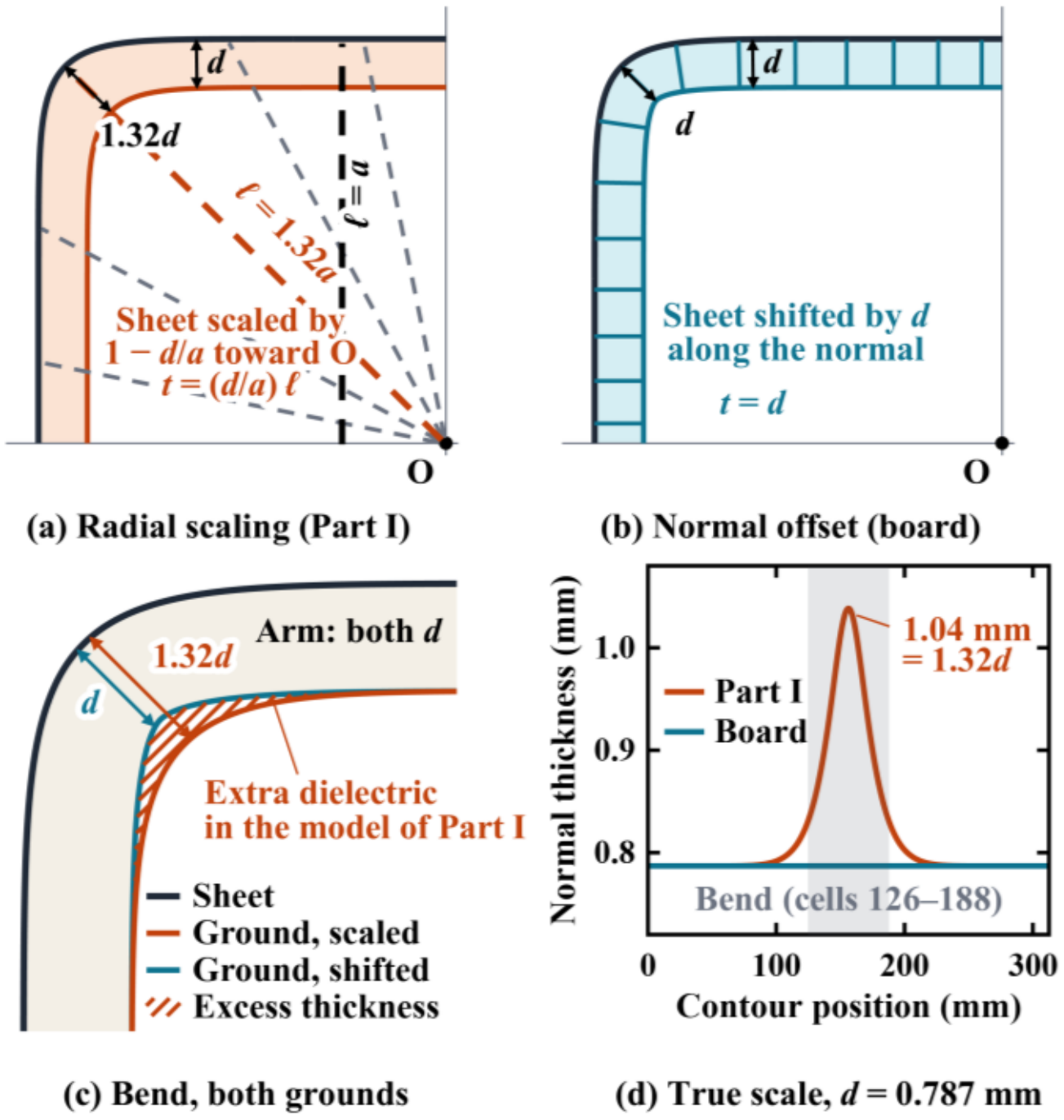

Fig. 6. Substrate geometry in the model of Part I and in the printed board. (a) Radial scaling toward O gives the normal thickness $t = (d/a)\ell$, where $\ell$ is the distance from O to the tangent line ($\ell \approx a$ on the arms, $1.32a$ at the apex). (b) Normal offset by $d$. (c) Both grounds at the bend; hatched: dielectric added by the radial scaling. In (a)–(c), $d = 0.12a$. (d) Normal thickness along the contour at true scale for the proposed design ($d = 0.787$ mm); the gray band marks the bend cells 126–188.

$$\boldsymbol{r}_g = \boldsymbol{r}_0 - d\,\hat{\boldsymbol{n}}, \tag{2}$$

as shown in Fig. 6(b). The sheet cells are unchanged, but the ground and dielectric cells move onto the parallel curves of (2). Their line element and Jacobian are scaled by the curvature of the sheet,

$$\left|\frac{\partial \boldsymbol{r}}{\partial u}\right| = |\boldsymbol{r}_0'(u)|\left(1 - \rho\kappa(u)\right), \tag{3}$$

where $\rho$ ($0 \le \rho \le d$) is the depth below the sheet and $\kappa$ is the curvature. On the straight arms, $\kappa \approx 0$, and (3) reduces to the line element of the sheet. Appendix A derives the unit normal $\hat{\boldsymbol{n}}$ and the curvature $\kappa$ of the contour (1), and from them the line element and Jacobian in (3).

*2) Self Terms of the Impedance Matrix*: In the reference design, the impedance matrix is filled with pulse basis functions and Galerkin testing, and the self term $Z_{mm}$ of each basis function $m$ contains the integral

$$\int_{C_m}\int_{C_m} H_0^{(2)}(k|\boldsymbol{r} - \boldsymbol{r}'|)\, ds\, ds' \tag{4}$$

over its segment $C_m$, with $k = k_0$. This integral is evaluated with the small-argument form of the Hankel function [28],

$$H_0^{(2)}(x) \approx 1 - j\frac{2}{\pi}\ln\left(\frac{\gamma x}{2}\right), \qquad \ln\gamma \approx 0.577, \tag{5}$$

which is an accurate approximation for the 20 basis functions per cell used there, each much shorter than the wavelength. For a printed realization, however, we use one basis function per cell, and each printed cell then corresponds to one current and one homogenized reactance, extracted in Section IV. The relative error of the small-argument form in the real part of a self term grows with the length $\Delta$ of the basis function,

$$\frac{\delta \mathrm{Re} Z_{mm}}{\mathrm{Re} Z_{mm}} \approx \frac{(k\Delta)^2}{24}, \tag{6}$$

which reaches 0.7% for $\Delta = \lambda_0/15$. This error is equivalent to a spurious resistance of about 0.3 Ω in each cell of the sheet. Because the surface-wave currents are strong, these small resistances dissipate about half of the incident power in an otherwise lossless model. The self terms are therefore evaluated with the complete Hankel function $H_0^{(2)} = J_0 - jY_0$ in (4), as derived in Appendix B.

*3) Plane-Wave Illumination*: The reference design is illuminated by a two-dimensional Gaussian beam with a waist radius of $\lambda_0$ in the plane of the corner and uniform along $z$. We replace it by a plane wave of amplitude $E_0$ incident normally on the input arm. In a wireless link, the transmitter is usually so far away that its wavefront is nearly planar over the surface. The efficiency of the resulting plane-wave-to-plane-wave transformation is referred to the power incident on the input arm, $aE_0^2/(2\eta_0)$ per unit length along $z$, where $a$ is the arm length including the bend and $\eta_0$ is the free-space impedance. The plane wave illuminates the whole metasurface, and 24% of this power falls on the bend.

*4) Reactance Profile with a Chosen Average*: In the reference design, the reactance changes abruptly by about 40 Ω at the two boundaries of the transport region, at $u \approx 2.30$ and 2.68 rad, marked on the contour in Fig. 4. Because the surface-wave propagation constant of a grounded reactive sheet depends on its sheet reactance $X_s$, these steps reflect part of the surface wave and contribute to the backward peaks of Fig. 5. The average reactance also affects the robustness of the design [29]. Its choice is a compromise, because a plane wave couples most easily into a surface wave whose wavenumber is close to that of free space, whereas a surface wave too close to the light cone is only weakly bound to the sheet. We therefore choose the average reactance and start the adjoint optimization from a uniform sheet with this reactance, within a bounded range around it. A grounded capacitive sheet supports a bound surface wave over a wide range of reactances. The optimization mainly adjusts the modulation and leaves the average reactance close to its starting value. The reactances of neighboring cells are also constrained by

$$|X_{n+1} - X_n| \le 6\ \Omega. \tag{7}$$

The reactance then has no abrupt steps along the sheet.

## *B. Proposed Metasurface and Initial Design*

With the modified model, we design a new homogenized impedance sheet that operates at 20 GHz, where $\lambda_0 = 15$ mm. Its sheet follows (1) with $p = 10$ and $a = b = 11\lambda_0 = 165$ mm and lies on a grounded substrate 0.787 mm thick with $\varepsilon_r = 2.2$. The sheet is divided into 313 cells of length close to $\lambda_0/15$, each carrying one basis function. A plane wave of amplitude $E_0$ illuminates the input arm. The prescribed field in front of the output arm is a plane wave of uniform amplitude that leaves along $-x$ over $\lambda_0 \le y \le 9\lambda_0$. Its amplitude $E_{\text{out}}$ is chosen so that the output plane wave of width $w = 8\lambda_0$ carries the same power as the plane wave incident on the input arm of length $a$,

$$E_{\text{out}} = \sqrt{\frac{a}{w}} E_0 \approx 1.17E_0. \tag{8}$$

The scattered field of the initial design, obtained directly from the prescribed field with the modified model, is shown in Fig. 7. Above the input arm, the reflected field is weak, as prescribed. Below the input arm, the scattered field forms a plane wave with the opposite phase to the incident wave and cancels it in the shadow of the ground plane. To the left of the output arm, a plane wave leaves along $-x$ over $\lambda_0 \le y \le 9\lambda_0$ with vertical phase fronts. As in the reference design, the initial impedance in Fig. 8 has both loss and gain. The sheet absorbs power over the input region and generates power over the output region.

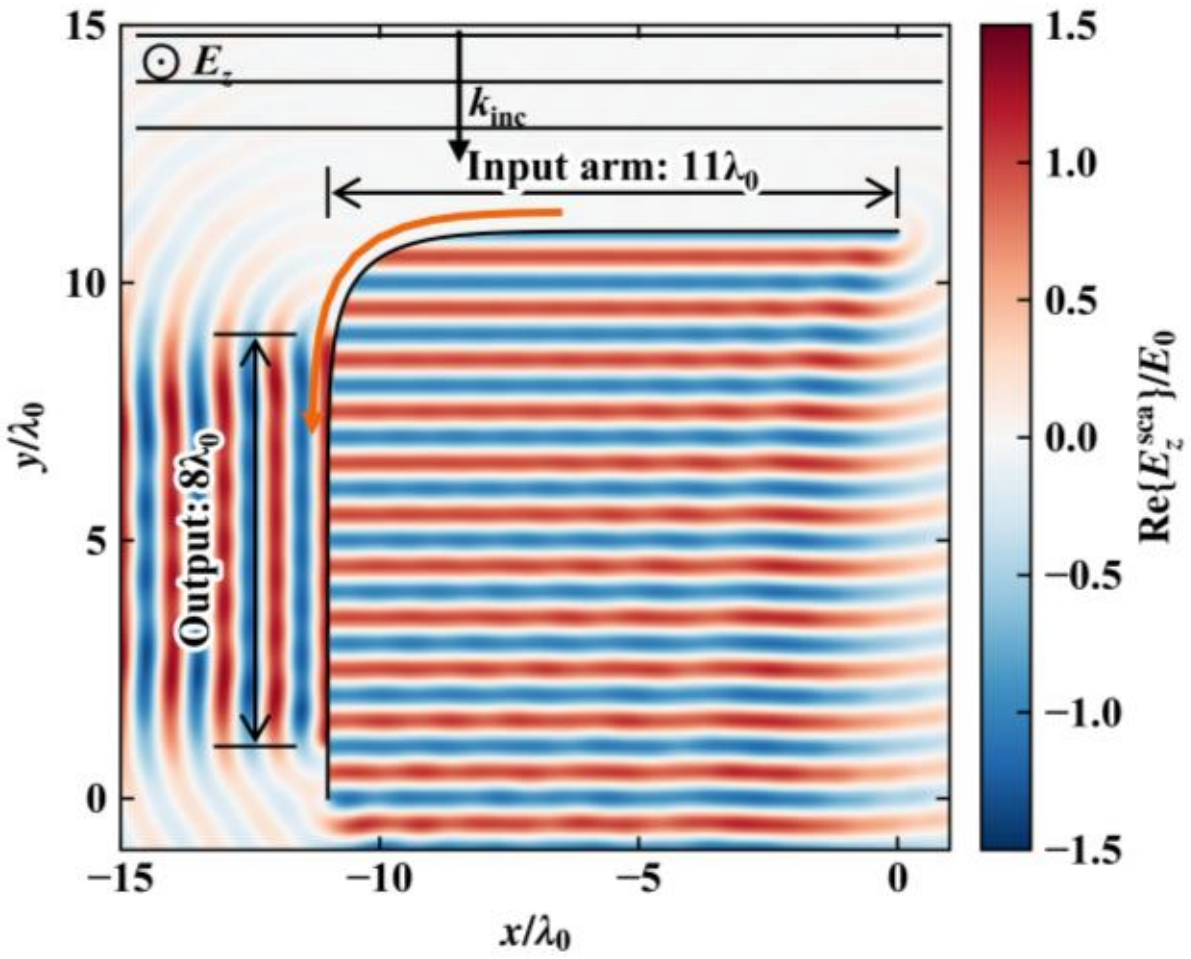

Fig. 7. Real part of the scattered electric field of the initial design, normalized to $E_0$. Dimension lines: $11\lambda_0$ input arm and $8\lambda_0$ output window. Straight arrow: incident plane wave of amplitude $E_0$, polarized along $z$; curved arrow: surface wave expected on the passive sheet around the bend.

### C. *Optimized Design*

To obtain a passive and lossless sheet, we use the initial design only to define the target field, the field that it scatters along a contour of the same shape as the sheet, $1\lambda_0$ outside it. The optimization starts from a uniform sheet impedance of $-j100\ \Omega$, the chosen average, rather than from the initial impedance. Within $-130\ \Omega \le X_\mathrm{s} \le -70\ \Omega$ and subject to (7), the adjoint optimization minimizes the objective function

$$\Phi = \frac{1}{2E_0^2}\sum_{q=1}^{Q}\left|E_q^{\mathrm{sca}} - E_q^{\mathrm{tar}}\right|^2 + \alpha\sum_{n=1}^{N-1}(X_{n+1} - X_n)^2, \quad (9)$$

where $E_q^{\mathrm{sca}}$ and $E_q^{\mathrm{tar}}$ are the scattered field of the lossless sheet and the target field at $Q = 100$ points on the same contour, and $X_n$ is the reactance of the $n$th of the $N = 313$ cells. The second term favors a smooth reactance profile. With $\alpha = 8 \times 10^{-7}\ \Omega^{-2}$, it contributes only 0.6% of the final value of $\Phi$. The optimized sheet impedance in Fig. 8 ranges from $-j130\ \Omega$ to $-j74\ \Omega$ and averages $-j100.3\ \Omega$. The largest step between cells reaches the $6\ \Omega$ limit in (7). On both arms, the reactance is modulated with a period $\Lambda$ of about $0.85\lambda_0$ and a peak-to-peak variation of about $32\ \Omega$. Over the bend, the modulation is weaker, and the mean impedance is about $-j93\ \Omega$.

As shown in Fig. 9, the optimized sheet couples the normally incident plane wave into a surface wave on the input arm and radiates it along $-x$ from the output arm in the form of the prescribed output field. Above the input arm, the reflected field remains weak. Radiation also appears at the two truncated ends of the sheet, to the right of the input arm and below the output arm, where the surface waves reach the ends of the sheet.

The tangential spectra in Fig. 10 identify the surface wave that carries the power. A uniform sheet with the chosen average reactance would support a surface wave with $\beta \approx 1.28k_0$ according to the dispersion relation of the grounded sheet [23]. As shown in the inset, the surface field of the optimized sheet has its dominant spectral peak at $|k_t| = 1.18k_0$ on the input arm and $1.15k_0$ on the output arm, equal to $2\pi/\Lambda_{\mathrm{in}}$ and $2\pi/\Lambda_{\mathrm{out}}$ within 0.5%, with modulation periods $\Lambda_{\mathrm{in}} = 0.844\lambda_0$ and $\Lambda_{\mathrm{out}} = 0.871\lambda_0$. The modulation gives the surface wave a spatial harmonic at $k_t \approx 0$, which couples to plane waves along the normal of the arm [30], [31]. Both dominant wavenumbers are lower than $1.28k_0$, and the MoM accounts for this by modeling the modulated sheet as a whole. Compared with the spectra of the reference design in Fig. 5, the dominant peaks move from $|k_t| \approx 2.0k_0$ to $1.2k_0$, the backward peaks drop from 0.71 and 0.62 to 0.24 and 0.29, and no peak appears between $2.5k_0$ and the sampling limit of $7.5k_0$. The remaining peaks at $k_t > 0$ are consistent with two waves traveling against the main surface wave: on the input arm, the normally incident wave also couples into a surface wave toward the right end, and on the output arm, part of the surface wave is reflected at the lower end of the sheet. The second spatial harmonic of the main wave, at $k_t = 2\pi/\Lambda$, may also contribute to these peaks.

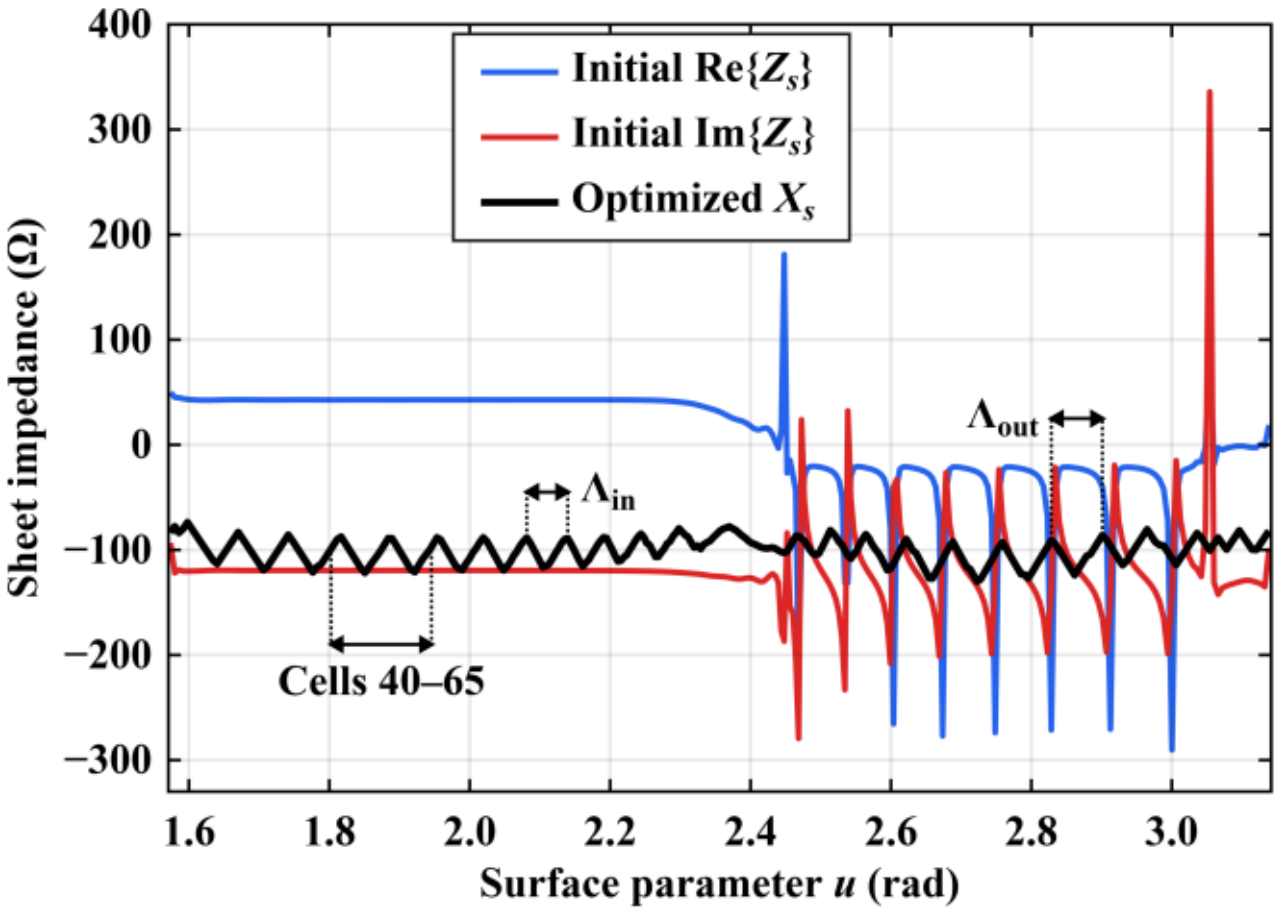

Fig. 8. Initial complex sheet impedance and optimized reactance of the proposed metasurface. Arrows: cells 40–65, shown as a printed pattern in Section IV, and modulation periods $\Lambda_{\mathrm{in}}$ and $\Lambda_{\mathrm{out}}$ on the two arms.

To calculate the power escaping at the two ends of the sheet, we integrate the power flow of the total field over the closed boundary marked in Fig. 9, at a height $h = 0.5\lambda_0$ above the sheet. All powers below are normalized to $P_{\mathrm{in}}$, the power of the incident plane wave over the length $a$ of the input arm. It equals the inflow through the blue dashed line in Fig. 9. At the input end of the sheet, to the right of the input arm, $0.089\ P_{\mathrm{in}}$ leaks out. At the output end, below the output arm, $0.074\ P_{\mathrm{in}}$ leaks out. The remaining $0.837\ P_{\mathrm{in}}$ leaves through the output side of the boundary. This is a net value, because about $0.045\ P_{\mathrm{in}}$ of the incident wave enters through the short step of the boundary at the corner. The output-window efficiency $\eta_{\mathrm{out}}$ of Section IV-C is slightly higher, because it counts only the scattered field within the output window and does not include this inflow.

## IV. UNIT-CELL REALIZATION OF THE METASURFACE

Section III gives a homogenized sheet of 313 cells with sheet impedances from $-j130\ \Omega$ to $-j74\ \Omega$. The key step toward a printed board is to replace each cell of this homogenized sheet by a printed metallic structure. We use the two-finger IDC of Fig. 11 in each cell and set its reactance through the finger overlap length. Our conference paper [29] verified an earlier corner design with gap-capacitor cells by simulation. This paper adds the improved model of Section III, an angle-dependent mapping, a loss analysis, and measurements.

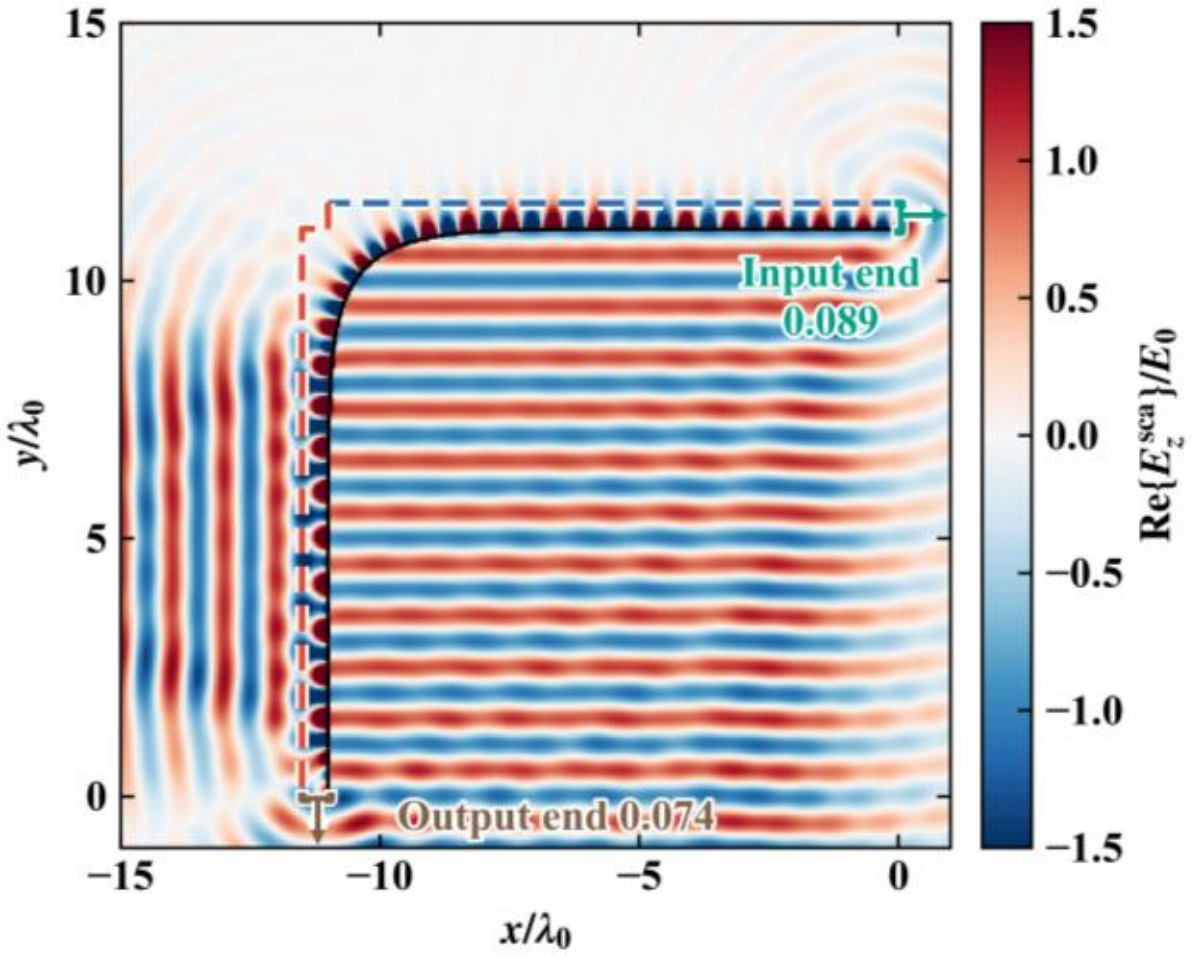

Fig. 9. Real part of the scattered electric field of the optimized sheet, normalized to $E_0$. Dashed lines: closed boundary used for the power-flow integration. Values: power that leaks out at the two ends of the sheet, normalized to $P_{\mathrm{in}}$.

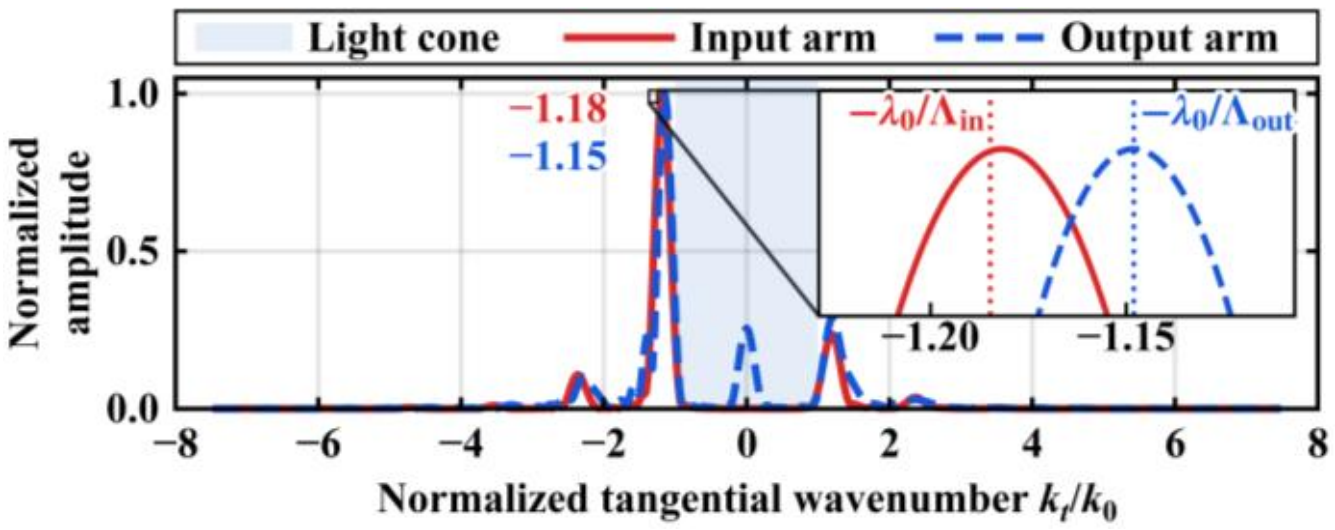

Fig. 10. Tangential spectra of the scattered field of Fig. 9 on the two straight arms, processed as in Fig. 5. The curves stop at the sampling limit $|k_t/k_0| \approx 7.5$. Inset: tips of the dominant peaks; dotted lines: $-2\pi/\Lambda$ over $k_0$, i.e., $-\lambda_0/\Lambda$.

## *A. IDC Cell and Reactance Extraction*

The structure of the two-finger IDC is shown in Fig. 11(a). Each cell is $\Delta \approx \lambda_0/15 \approx 1.0$ mm wide along the contour and $2\Delta$ long along $z$, and carries two copper electrodes of width $0.8\Delta$. Each electrode has one 0.3 mm wide finger. The two fingers overlap over a length $L$, called the finger length below, and all gaps are 0.2 mm. Neighboring cells and neighboring rows have mirrored orientations, so that adjacent cells share their bus lines. The pattern is etched in 17.5 μm (0.5 oz) copper on a 0.787 mm RT/duroid 5880 substrate ($\varepsilon_r = 2.2$, loss tangent $\tan \delta = 0.0009$) with a copper ground on the back. The overlap $L$ sets the cell capacitance and therefore its sheet reactance.

Fig. 11(a) and (b) show the COMSOL model used to extract the sheet reactance. In the local coordinates $s$ along the contour and $n$ along the normal, a single cell lies at $n = 0$ on a dielectric half-space with $\varepsilon_r = 2.2$ and air above. Perfect magnetic conductor (PMC) walls at $s = \pm\Delta/2$ and perfect electric conductor (PEC) walls at $z = \pm\Delta$ make the cell part of an infinite array that is illuminated at normal incidence with the electric field along $z$, the direction of the fingers. The extracted reactance therefore applies to a cell surrounded by identical cells. This assumption is justified here because the optimization limits the step between neighboring cells in (7) and the cell is much smaller than the wavelength. A general extraction for strongly aperiodic cells is given in [32]. The ports at $n = \pm\lambda_0/4$ are de-embedded to $n = 0$, and the shunt impedance of the resulting two-port gives the sheet reactance $X_s = \mathrm{Im}\{Z_{21}\}/2$ [29], where the factor 1/2 is the width-to-height ratio of the $\Delta \times 2\Delta$ cell.

The resulting sheet reactance versus finger length is shown by the solid red curve of Fig. 11(d). The extracted reactance converges at a copper mesh of $\lambda_0/1500$. At 20 GHz, as $L$ grows from 0.6 mm to 1.5 mm, $Z_s$ changes from $-j147\ \Omega$ to $-j70\ \Omega$, covering the design range of $-j130\ \Omega$ to $-j74\ \Omega$.

## *B. Mapping and Conformal Layout*

With the relation between reactance and finger length in Fig. 11(d), the homogenized impedance sheet can be replaced by printed IDC cells. Each optimized reactance is converted into a finger length with this curve. The resulting finger lengths range from 0.740 mm to 1.439 mm. The optimized reactance and the printed pattern of cells 40–65 on the input arm are shown in Fig. 12.

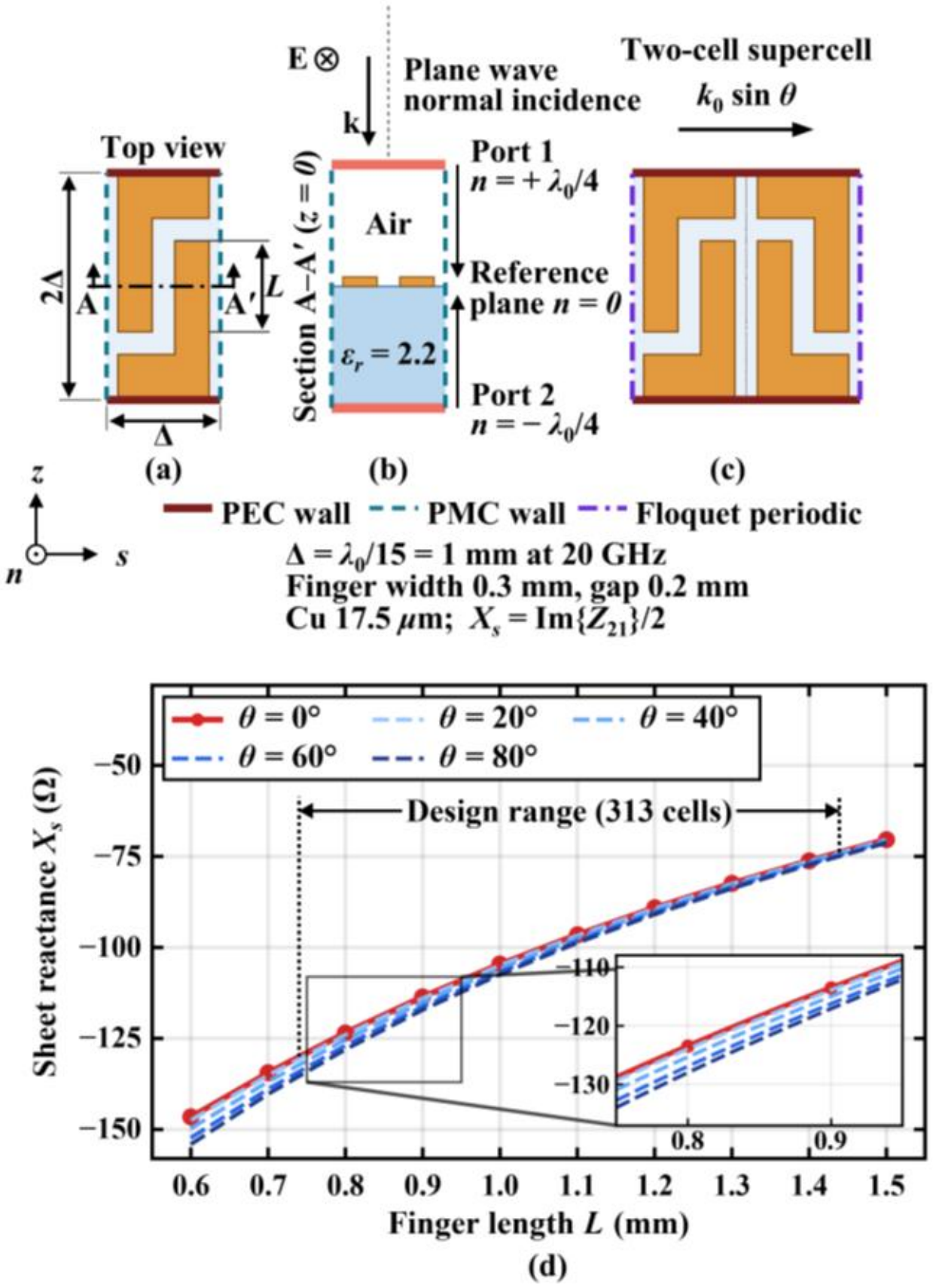

Fig. 11. Sheet-reactance extraction of the two-finger IDC cell at 20 GHz. (a) Top view and (b) section A–A′ at $z = 0$ (not to scale) of the single-cell model. (c) Top view of the two-cell supercell used for the oblique-incidence correction (not to scale). (d) $X_s$ versus $L$ ($e^{j\omega t}$ time convention) at normal incidence and, dashed, at the oblique angles $\theta$ of the bend cells.

In the bend, sketched in Fig. 13, the plane wave no longer arrives along the local normal. The angle $\theta$ between the local normal and $+y$ grows from 5° at cell 126 to 85° at cell 188, and the reactance of the IDC changes with $\theta$ for the transverse-electric incidence of the design. We compute this change with the supercell of Fig. 11(c), in which two mirror-image cells lie between Floquet-periodic boundaries along $s$. Unlike the PMC walls of the single cell, these boundaries impose the tangential wavenumber $k_0 \sin \theta$ of the oblique wave while keeping the mirrored arrangement of the printed pattern. At $\theta = 0$, the supercell reproduces the reactance of the single cell within 0.1 Ω. The normal-incidence curve is therefore computed with the single cell, which has half as many unknowns, and the supercell gives only the angular correction $X_\mathrm{s}(\theta) - X_\mathrm{s}(0)$. The result for $\theta$ = 20°–80° is shown by the dashed curves of Fig. 11(d). The magnitude of $X_\mathrm{s}$ grows with $\theta$, by up to 5.3 Ω at 80° for the shortest fingers used in the design and by 1.1 Ω for the longest ones. Each bend cell is therefore mapped with the curve at its own angle, estimated linearly between the computed angles and limited to 80°. This correction lengthens the fingers of cells 126–188 by 1–33 μm, 14 μm on average. Without it, the output-window efficiency of the lossless full-wave model of Section IV-C falls from 87.2% to 82.0%. The correction does not describe the full spatial dispersion seen by the bound surface wave, so the complete pattern is verified in Section IV-C.

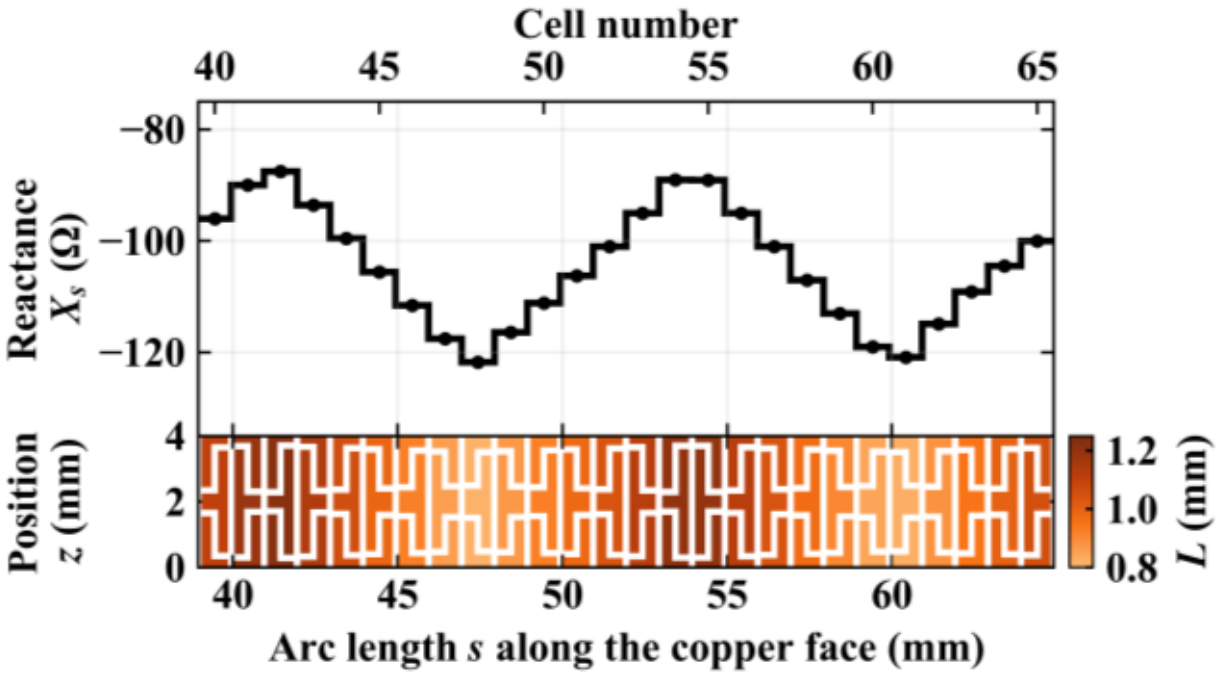

Fig. 12. Cells 40–65 (marked in Fig. 8): optimized reactance and printed IDC pattern over two rows on a common arc-length axis $s$, measured from the end of the input arm, with cell $m$ centered at $s = (m - 1/2)\Delta$. A darker copper color marks a longer finger overlap $L$.

The cells are placed at equal arc length along the copper face, so that the pattern is printed on a flat board of 312.6 mm × 150 mm, with 313 cells along the contour and 75 rows of cells, each 2 mm long, along $z$. The board is then formed to the corner on an aluminum support. On the arms the cells remain planar. In the bend, each flat cell of width $\Delta$ is wrapped onto the copper face over an arc of the same length $\Delta$, and the cell edges lie along the local normals, as sketched in Fig. 13. The fingers run along $z$, so their lengths are unchanged, and the finger widths and gaps are kept along the contour.

## *C. Full-Wave Verification*

To verify the cell mapping and the conformal layout, we simulate the printed board in COMSOL with the complete copper pattern of the 313 cells on the grounded 0.787 mm substrate. One row of cells, 2 mm long along $z$, lies between PEC walls at $z = \pm 1$ mm that represent the mirror symmetry of neighboring rows. The plane wave of Section III-A illuminates the input arm in a scattered-field formulation. The computational domain of $20\lambda_0 \times 20\lambda_0$ is surrounded by a perfectly matched layer $1.5\lambda_0$ thick.

The real part of the scattered electric field of the printed board is shown in Fig. 14(a), with a lossless substrate and lossless (PEC) metal. The field agrees with that of the homogenized sheet in Fig. 9. The surface wave travels along the input arm without a visible standing wave, follows the bend, and leaves the output arm as a plane wave toward $-x$. The field amplitude on the line $2\lambda_0$ in front of the output arm is compared in Fig. 14(b). Over nearly the whole output window, the beam of the printed board stays within 1.4 dB of that of the homogenized sheet, and its root-mean-square (rms) amplitude over the window is 0.15 dB higher. The tangential spectra of the scattered field 1 mm above the two straight arms, where the near field of the fingers has decayed, are compared in Fig. 14(c). The dominant peaks of the printed board lie at $|k_t| = 1.17k_0$ and $1.13k_0$, $0.01k_0$ below those of the homogenized sheet at the same height. The backward peaks reach 0.15 and 0.26 of the forward amplitude, against 0.23 and 0.28 for the homogenized sheet at the same height.

We define the output-window efficiency $\eta_\mathrm{out}$ as the time-averaged power of the scattered field through an $8\lambda_0$ window on the line $2\lambda_0$ in front of the output arm ($\lambda_0 \le y \le 9\lambda_0$), normalized to $P_\mathrm{in}$. For the lossless printed board, $\eta_\mathrm{out}$ = 87.2%, close to the 86.4% that the MoM gives for the homogenized sheet of Fig. 9.

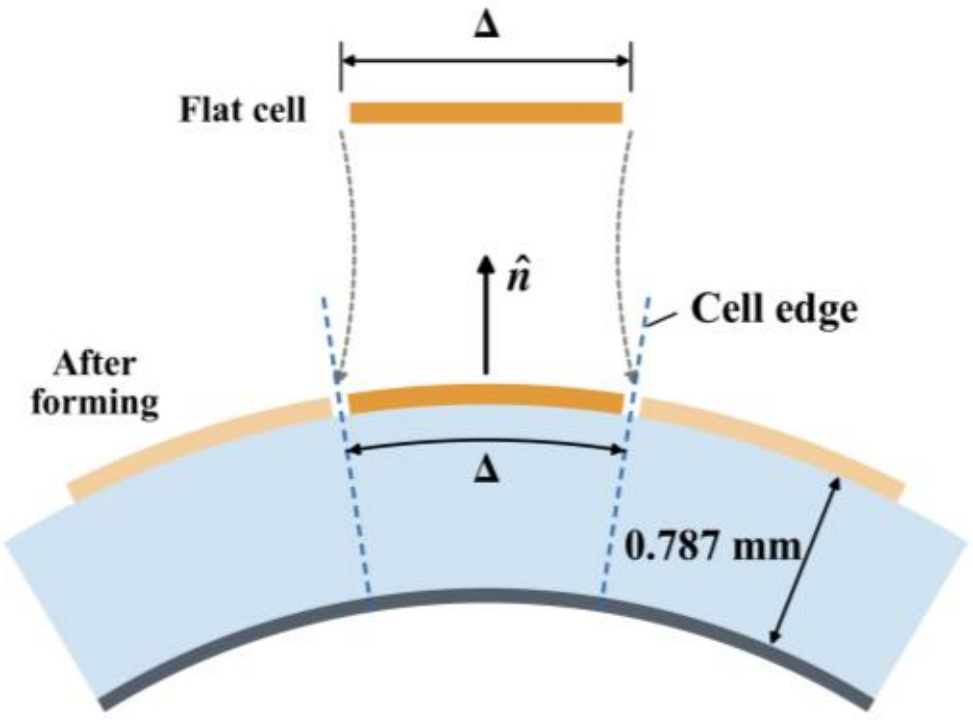

Fig. 13. Side view (not to scale) of one row of printed cells in the bend: the flat cell of width $\Delta$ wrapped onto the copper face.

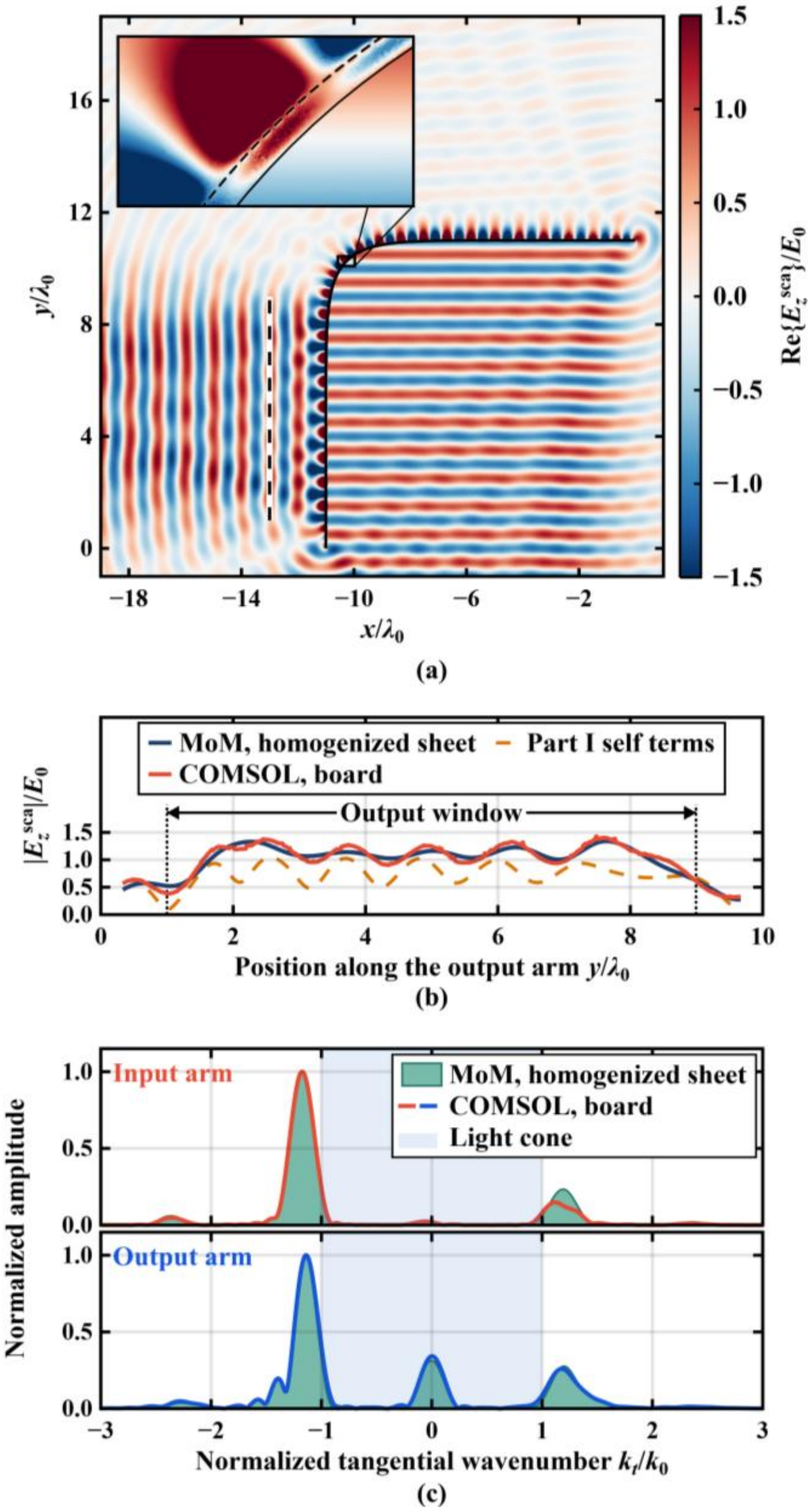

Fig. 14. Lossless printed board (COMSOL) at 20 GHz. (a) $\mathrm{Re}\{E_z^{\mathrm{sca}}\}/E_0$; inset: copper (dashed) and ground (solid) at the apex. (b) $|E_z^{\mathrm{sca}}|/E_0$ along the extended vertical dashed line in (a); dashed curve: MoM with the self terms of Part I. (c) Tangential spectra 1 mm above the straight arms, normalized to their peaks.

Section IV-D adds the material losses of the fabricated board one at a time and evaluates the output penalty of each, as shown in Fig. 15.

### *D. Loss Analysis of the Printed Metasurface*

We solve the full-wave model of Section IV-C four times at 20 GHz and add the losses one at a time. Run A has PEC metal and a lossless substrate. Run B adds the dielectric loss of the substrate, $\tan \delta = 0.0009$. Run C also models the IDC copper as an impedance boundary with the conductivity of copper, $5.998 \times 10^7$ S/m, and run D models the ground as a copper layer of the same conductivity with a transition boundary condition. The copper is about 38 skin depths thick at 20 GHz, so these conditions describe it accurately. The drop of $\eta_{\text{out}}$ between consecutive runs is the output penalty of each loss.

The substrate loss lowers $\eta_{\text{out}}$ from 87.2% to 73.7%. The IDC copper lowers it further to 60.1% and the copper ground to 57.2%. The substrate and the IDC copper cause nearly equal output penalties of 13.5 and 13.6 percentage points, and the copper ground a much smaller one. The IDC copper lowers the output 4.7 times as much as the ground. In each cell the current is confined to the fingers, 0.3 mm wide, whereas in the ground it spreads over the full cell width of 1 mm; for the same current, the narrower conductor has the higher ohmic loss. The change of the field caused by each loss is mapped in Fig. 15(a)–(c), and the field with all losses is shown in Fig. 15(d). Each loss lowers the output beam nearly uniformly along the window and leaves its direction unchanged. The simulations assume smooth copper; the surface roughness of the fabricated copper would lower $\eta_{\text{out}} = 57.2\%$ further.

With the improved model of Section III and its realization with printed IDC cells, the full-wave simulations show that the printed metasurface converts the incident plane wave into the output beam, with an output-window efficiency of 57.2% when all losses are included. To verify this prediction, two boards, one of which is shown in Fig. 16, were fabricated by the Defence Science and Technology Group (DSTG); their measurements are presented in Section V.

## V. EXPERIMENTAL VALIDATION

The two boards were used for two different measurements. The scattering response of one board was measured over frequency and angle in the anechoic chamber at DSTG. The near field of the other board was scanned at Virginia Tech to obtain the field distribution in front of the output arm and the transport efficiency. Both boards carry the copper pattern of Section IV, etched on a 0.787 mm thick RT/duroid 5880 laminate. Inspection with a laser confocal scanning microscope (Keyence VK-X3000) showed gap deviations of up to 16 μm from the nominal design. The fabricated board is shown in Fig. 16(a), and a micrograph of its unit cells with four measured gap widths is shown in Fig. 16(b). The board is bent with the printed face outward and fastened with nylon screws to a machined aluminum support with the corner profile of Section III.

### *A. RCS and Bistatic Transmission*

The quasi-monostatic RCS and the bistatic transmission of the board were measured in an anechoic chamber at DSTG. The RCS was recorded from 2 to 30 GHz for horizontal and vertical polarizations, and the bistatic transmission from 10 to 30 GHz for vertical polarization (the polarization of the design).

For the quasi-monostatic RCS, separate transmitting (Tx) and receiving (Rx) horns (MVG QH2000, dual polarized) were placed 0.4 m apart, 4.5 m from the center of rotation, where the board stands on a turntable, as shown in Fig. 17(a). The RCS is reported for the azimuth at which the horns face the input arm. The horns were connected to a Keysight N5225B network analyzer, and a sheet of absorber between them reduced their direct coupling. Seen from the board, the angle between the two horns is about 5°. The measurement result is shown in Fig. 18(a). The data are calibrated with a 150 mm square metal plate, filtered with a finite impulse response filter, and transformed to the far field with the technique of [33], which includes the 5° angle between the horns. The technique corrects the near-field effects in the horizontal plane only. In horizontal polarization, the RCS rises with frequency, as for a metal plate of the same size. In vertical polarization, the RCS drops to 0.77 dBsm at 19.77 GHz, 13.0 dB below that in horizontal polarization, and stays more than 10 dB below it from 19.57 to 20.04 GHz. In this band the board returns little of the incident power toward the source, as expected when the power is carried around the corner; the bistatic measurement below confirms this.

To examine the scattering toward the output arm, transmission was measured in vertical polarization with the receiving horn (MVG QH2000) 4.5 m and the transmitting horn (ETS-Lindgren 3116C, linearly polarized) 1.0 m from the center of rotation, and the azimuths of both horns were scanned independently. The setup is shown in Fig. 17(b). The response was normalized to the direct transmission between the two horns, aligned at azimuths of ±90°, without the board or its aluminum support present. Finite impulse response filtering was applied to emulate a spatial gate centered on the board and its aluminum support. The resulting transmission at 19.96 GHz is shown versus both azimuths in Fig. 18(b), measured in steps of 1°. It reaches a maximum of −1.04 dB for a transmit azimuth of −45° and a receive azimuth of 47°, measured from the symmetry plane of the corner. At these angles, each horn faces one arm of the corner, as intended by the design. The transmission at these angles is shown versus frequency in Fig. 18(c). It has a peak about 17 dB above the level at other frequencies. The peak lies in the band of reduced RCS in Fig. 18(a). The coincidence of this peak with the reduced RCS confirms the enhanced coupling between the input and output arms in this band; the near-field measurement of Section V-B, with the setup of Fig. 19, quantifies the transported power.

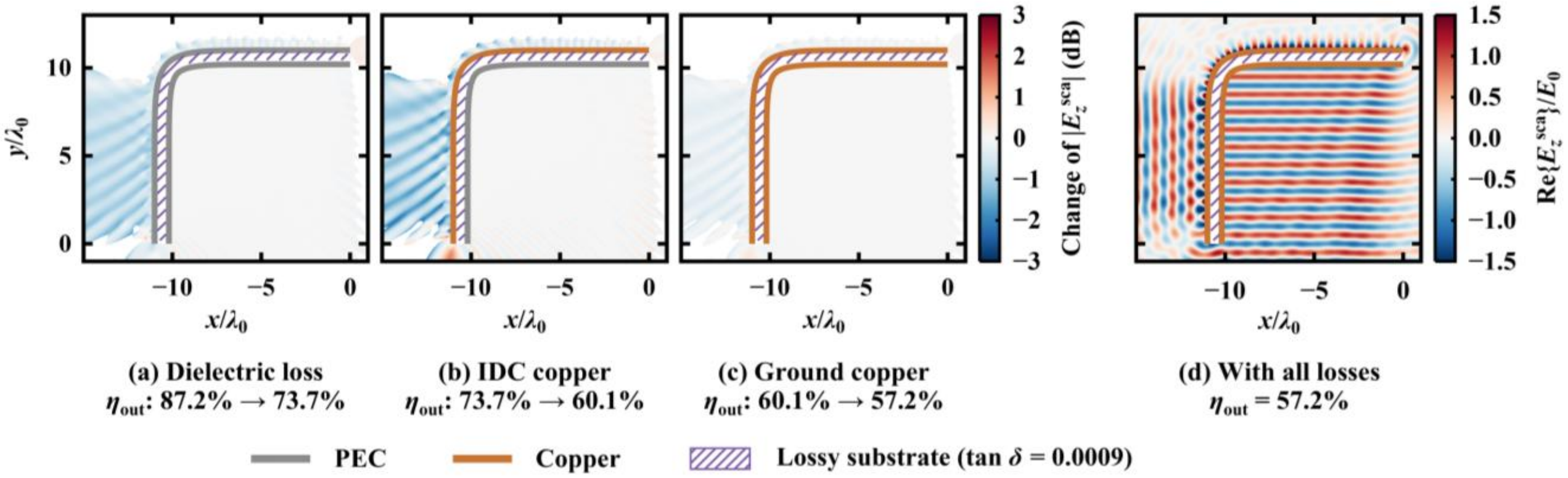

Fig. 15. Full-wave (COMSOL) runs of Section IV-D at 20 GHz. Change of $|E_z^{\text{sca}}|$ in dB caused by (a) the dielectric loss, (b) the IDC copper, and (c) the ground copper, left blank where either field is below $0.35E_0$. (d) $\text{Re}\{E_z^{\text{sca}}\}/E_0$ with all losses. Layer thickness not to scale.

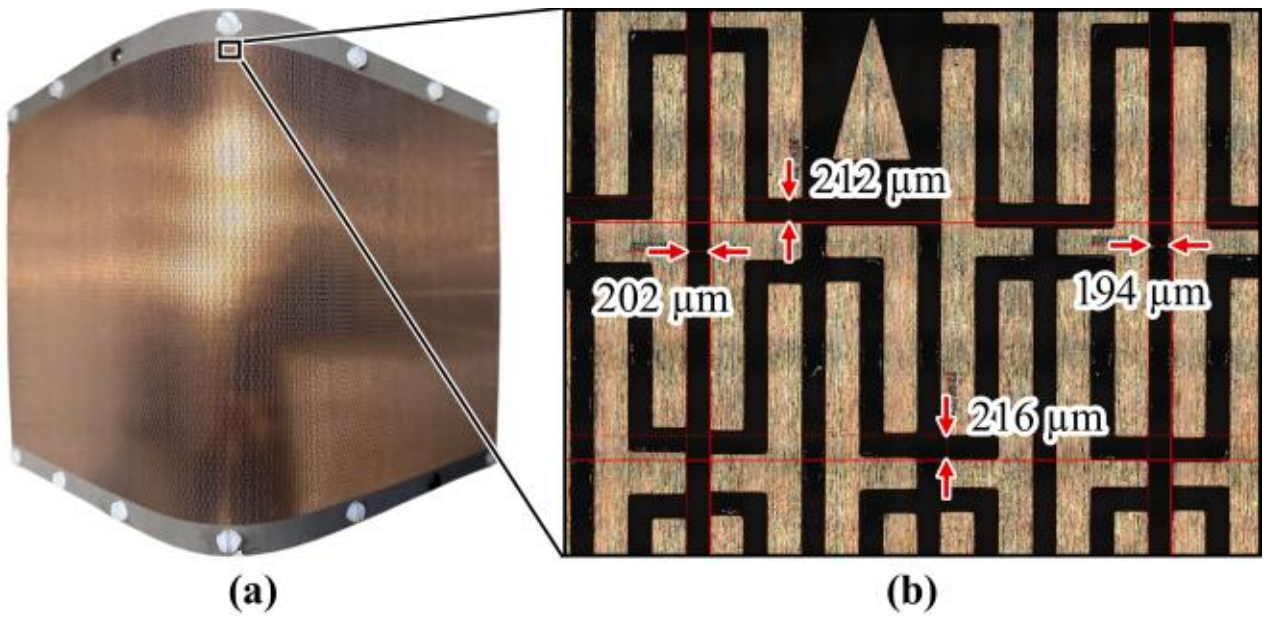

Fig. 16. Fabricated board. (a) Board bent to the corner profile and held on its support. (b) Laser confocal micrograph of the cells at the etched apex mark, with four measured gap widths (design: 200 μm).

The −1.04 dB transmission is relative to the direct coupling between the two horns and does not account for the effective aperture of the board, so it is not the transport efficiency.

## *B. Near-Field Efficiency*

To examine the output near field, presented in Fig. 20, and evaluate the transport efficiency, a planar near-field measurement system was built at Virginia Tech, as shown in Fig. 19. The board stands in the quiet zone of a Rohde & Schwarz (R&S) ATS800B compact range that illuminates the input arm with a quasi-plane wave. The reflector antenna feed is connected to port 1 of an R&S ZVA40 vector network analyzer. An open-ended WR-42 waveguide probe (A-INFO 42EWGK) on port 2 is moved by a planar scanner over a plane 30 mm ($2\lambda_0$) in front of the output arm. The scan covers 210 mm × 210 mm, and the transmission $S_{21}$ from 18 to 23 GHz is used at each point. The scanner follows the low-cost modular design of Stewart *et al.* [34].

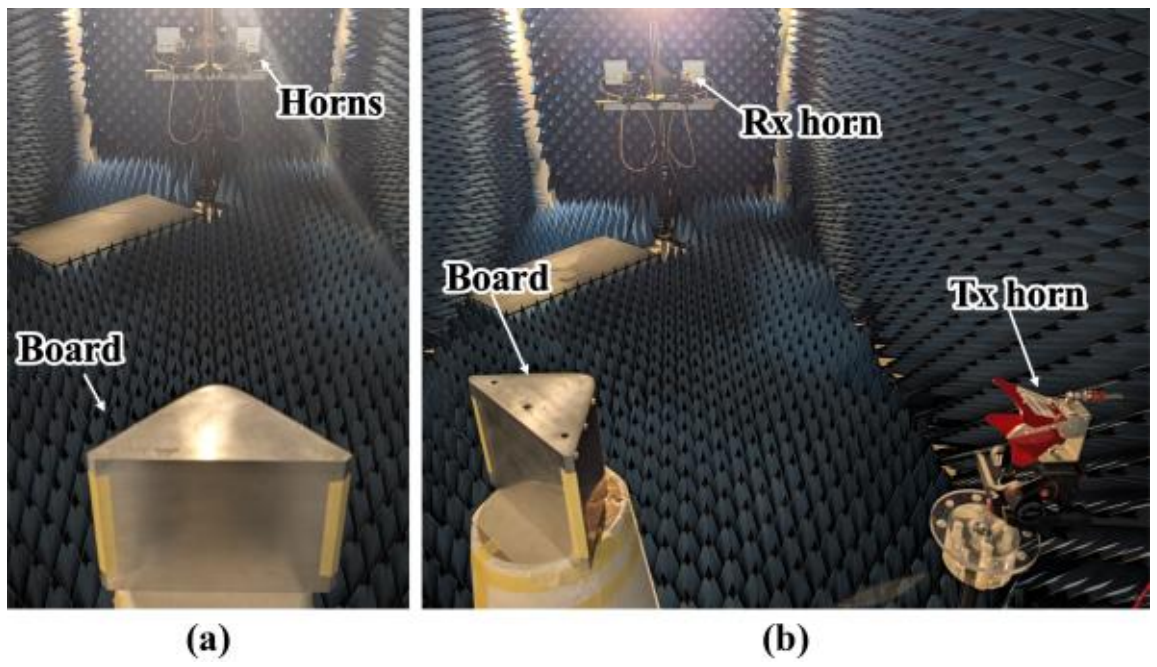

Fig. 17. Measurement setups in the anechoic chamber at DSTG. (a) Quasi-monostatic RCS, with the turntable at 0° azimuth. (b) Bistatic transmission.

The scanner is a three-axis gantry driven by stepper motors, with 850 mm of vertical and horizontal travel and 350 mm of travel toward the board. The scattering parameters are measured every 3 mm, and at each position the frequency sweep is triggered 0.2 s after the gantry has stopped.

The response at each point is time gated to keep the wave radiated by the output arm. To obtain the incident reference, the board is replaced by a flat aluminum plate (measuring 405 mm × 305 mm tilted by 45°) that redirects the compact-range wave into the scan plane as a lossless corner would. A scan of the empty chamber over the central 160 mm × 160 mm is subtracted from the board and plate scans, all converted to the same 1 mm grid. The measured efficiency is

$$\eta = \frac{w}{a} \cdot \frac{\left\langle \left| S_{21}^{b} \right|^2 \right\rangle_W}{\left\langle \left| S_{21}^{p} \right|^2 \right\rangle_W}, \tag{10}$$

where $\langle \cdot \rangle_W$ is the mean over a window $W$ of length $w$ = 120 mm ($8\lambda_0$) along the arm, centered on the output beam. Its height is either the central 100 mm of the board, called the central window, or the full 150 mm, called the full-height window. Both are marked in Fig. 20(a) and (d). The superscripts $b$ and $p$ stand for the scans with the board and with the plate. The factor $w/a = 8/11$ is the ratio of the window length ($8\lambda_0$) to the length of the input arm ($11\lambda_0$) and converts the ratio of power densities into a ratio of powers. With this normalization, $\eta$ is the measured version of the output-window efficiency $\eta_{\mathrm{out}}$ of Section IV-C: both refer the power through the same $8\lambda_0$ window to the power incident on the input arm over the same height. As a check, we removed the probe response from the plane-wave spectrum of each scan [35] and calculated $\eta$ from the power flux through the window. The two values differ by about one percentage point, so using $|S_{21}|^2$ in (10) is accurate enough.

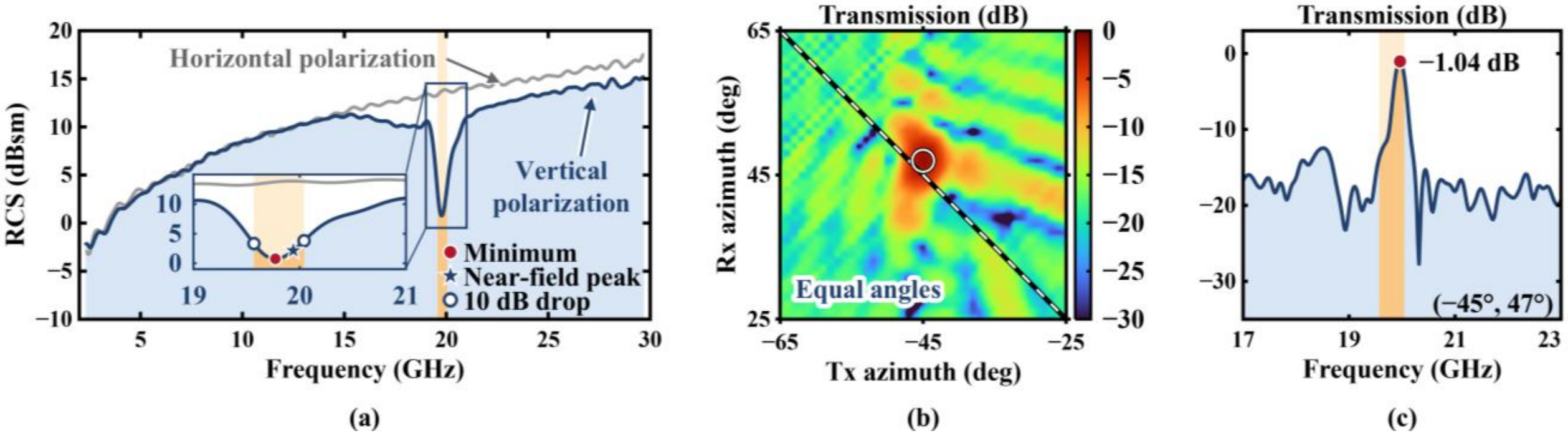

Fig. 18. Scattering measurements of the board. (a) Quasi-monostatic RCS. (b) Bistatic transmission at 19.96 GHz; dashed line: azimuths of equal magnitude and opposite sign. (c) Transmission at the angles of the maximum in (b). Orange band: RCS reduction above 10 dB.

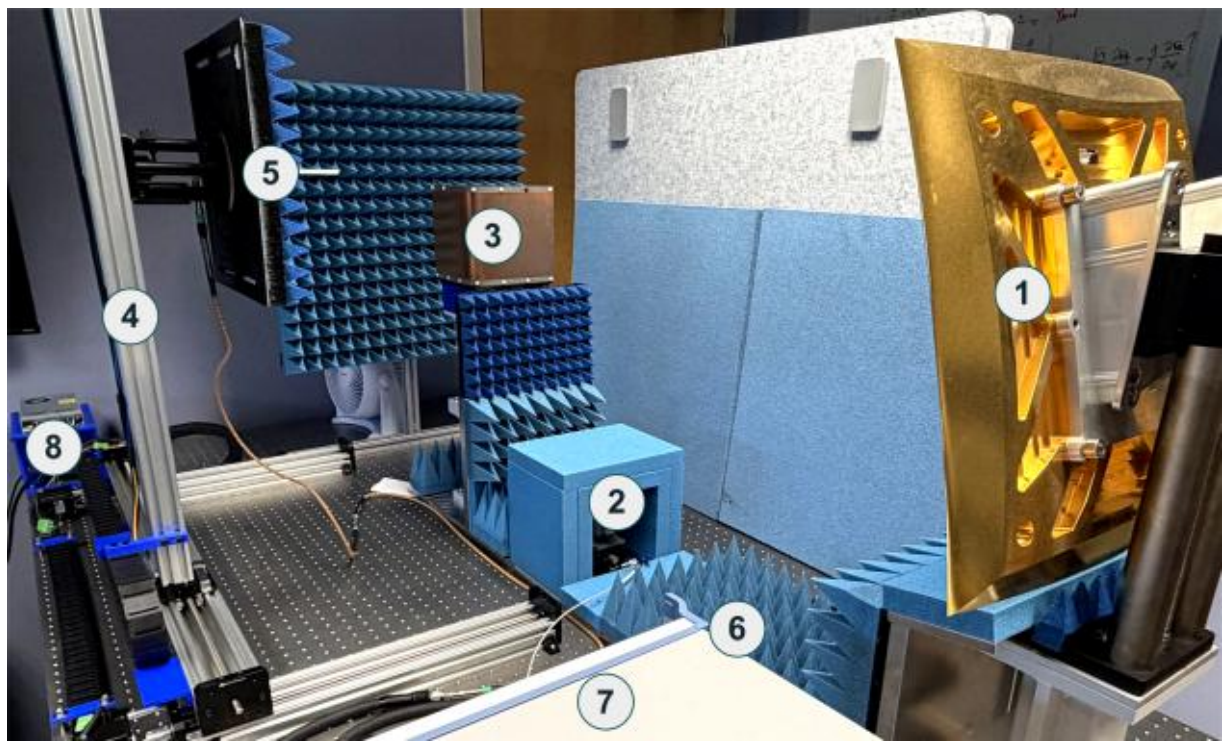

Fig. 19. Measurement configuration: 1 compact-range reflector, 2 feed antenna (port 1), 3 metasurface, 4 vertical arm of the scanner gantry, 5 receive probe (port 2), 6 RF absorber, 7 ZVA40 vector network analyzer, 8 microcontroller and stepper motor drivers.

The measured output near field at 19.94 GHz, the frequency of peak efficiency, is shown in Fig. 20(a). The output beam weakens toward the top and bottom edges of the board. The design assumes a sheet that does not change along $z$, and the incident electric field is polarized along $z$. The $z$-directed currents on the cells are therefore truncated at these edges, and the cells in the edge rows do not realize the reactance extracted for an infinite array in Section IV. The efficiency $\eta$ is evaluated over both windows, as plotted in Fig. 21; in the central window the beam is least affected by the edges. The central window contains 87% of the squared field amplitude over the 160 mm × 160 mm area shown, and the full-height window contains 94%. Over the central window, the phase of the measured field in Fig. 20(b) deviates from its mean by 20° rms, and the fitted wavefront is tilted by about 0.5° from the scan plane. The measured rms profile along the arm in Fig. 20(c) has a similar level to that of the lossy full-wave model at 20 GHz and a smaller ripple of nearly the same period, about 18 mm.

The two efficiencies are plotted versus frequency in Fig. 21. In both cases, the plate reference is averaged over the same window. The incident power density is taken as uniform along the input arm, since the amplitude of the plate reference, averaged over the central 100 mm, has a standard deviation of only 0.5 dB along the arm at 19.94 GHz, as shown in Fig. 20(c). Over the central window, $\eta$ peaks at 54.2% at 19.94 GHz, 0.3% below the design frequency, and stays above half of this value from 19.82 to 20.06 GHz. At 20 GHz, $\eta$ = 48.9%. The peak at 19.94 GHz lies within the band of reduced RCS in Fig. 18(a) and is close to 19.96 GHz, the frequency of maximum transmission in Fig. 18(c). Over the full height, $\eta$ peaks at 40.6% at the same frequency, with a half-power band from 19.82 to 20.09 GHz. With all losses (run D in Section IV-D) and smooth copper, the full-wave model gives $\eta_{\mathrm{out}}$ = 57.2% at 20 GHz. The measured peak over the central window is within 3.0 percentage points of this value. At 20 GHz, the difference is 8.3 percentage points, mainly because the peak is shifted; the shift may be caused by the tolerances of the substrate permittivity and the copper thickness, and by the bending of the board onto its support.

## VI. CONCLUSION

In previous work, the MoM-based design method of the corner metasurface was introduced and verified with a homogenized impedance sheet. This paper takes the design to a fabricated and measured device. Three modifications of the method make a printed realization possible: a substrate of constant normal thickness, self terms evaluated with the complete Hankel function, and an optimization that starts from a chosen average reactance with bounded steps between cells. The optimized sheet is realized with printed unit cells whose reactance is extracted by full-wave simulation, and the printed board is validated by full-wave simulation and measurement. The spectral analysis identifies surface waves as the mechanism that carries the incident power around the corner.

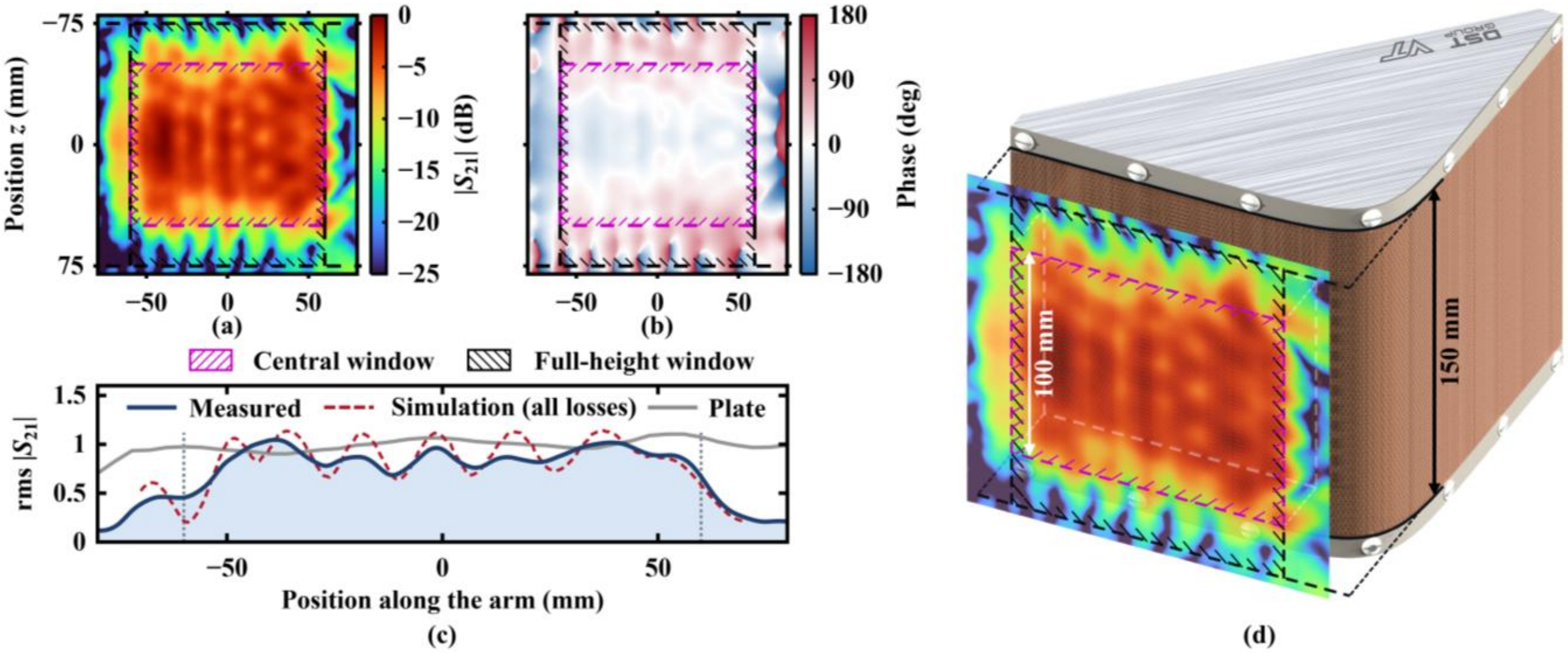

Fig. 20. Measured output near field at 19.94 GHz, 30 mm in front of the output arm. (a) $|S_{21}|$ relative to its peak. (b) Phase, relative to its mean over the central window. (c) rms of $|S_{21}|$ over $|z| \leq 50$ mm along the arm, normalized to the plate reference; simulation at 20 GHz; dotted lines: edges of the windows. (d) Rendering of the board with the measured field on the scan plane. In (a) and (b), the horizontal axis is that of (c), positive toward the bend, and $z$ points downward.

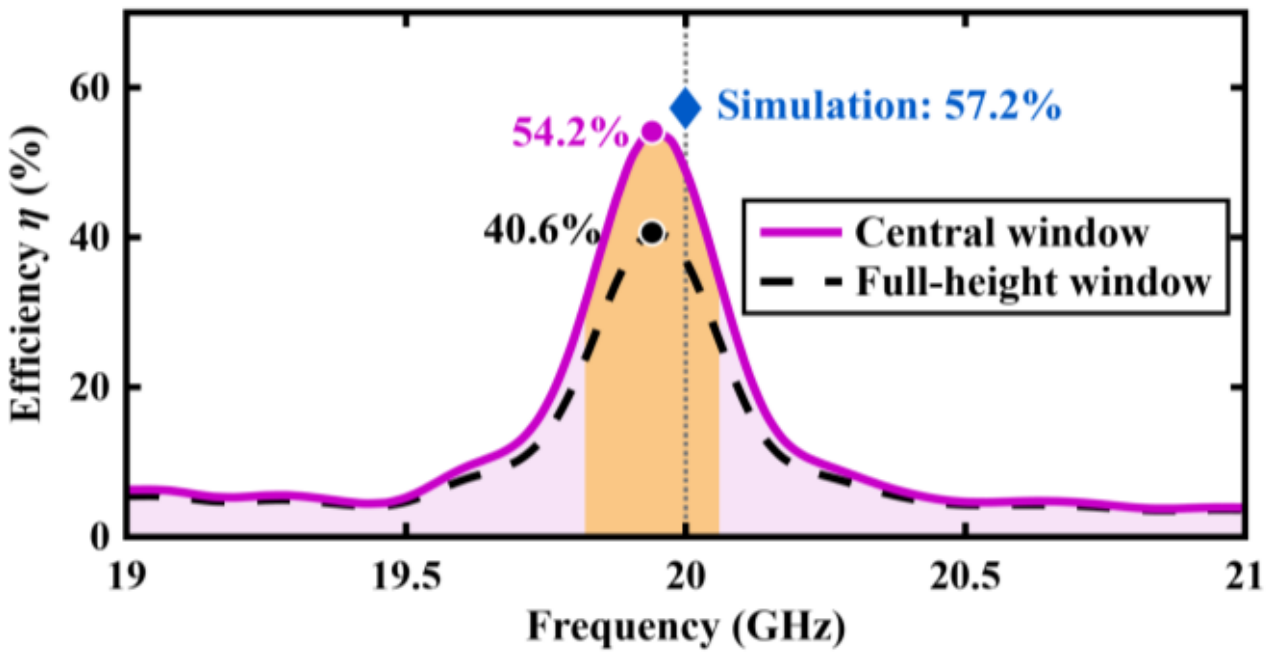

Fig. 21. Measured efficiency $\eta$ of the board versus frequency over the central and full-height windows. Orange: half-power band of the central window; dotted line: design frequency. Diamond: simulation with all losses.

A passive and lossless sheet of 313 cells designed at 20 GHz sends 86.4% of the incident power through the output window. Each cell is realized by a two-finger IDC whose finger overlap sets the reactance. The full-wave model of the complete printed pattern reproduces the field of the homogenized sheet, and the substrate and copper losses lower its output-window efficiency from 87.2% to 57.2%. The measured quasi-monostatic RCS and bistatic transmission show enhanced coupling between the input and output arms near 20 GHz, in the band of reduced RCS. The measured efficiency peaks at 19.94 GHz, with 54.2% over the central 100 mm of the board height and 40.6% over the full 150 mm. The measured peak over the central 100 mm is within 3 percentage points of the 57.2% predicted at 20 GHz by the full-wave model with all losses. At 20 GHz, the measured efficiency over the central 100 mm is 48.9%. These results validate the design method and its printed realization.

## APPENDIX

This appendix derives, in the notation of Part I [23], the two changes of the MoM described in Section III-A: the constant-thickness substrate (Appendix A) and the self terms of the impedance matrix (Appendix B).

### *A. Constant-Thickness Substrate*

The sheet lies on the superquadric contour (1). The point of the contour at the polar angle $u$ is

$$\boldsymbol{r}_0(u) = f(u)(\cos u, \sin u), \tag{A1}$$

$$f(u) = B^{-1/p}, \qquad B = \xi^p + \zeta^p, \tag{A2}$$

where $\xi(u) = -\cos u/a$ and $\zeta(u) = \sin u/b$ for $\pi/2 \leq u \leq \pi$. In Part I, the dielectric layers and the ground are generated by scaling the contour toward the origin with the radial coordinate $v$,

$$\boldsymbol{r}(u, v) = v\boldsymbol{r}_0(u), \tag{A3}$$

where $v = 1$ gives the sheet and $v = 1 - d/a$ the ground. To first order, two layers that differ by $d/a$ in $v$ are separated along the local unit normal $\hat{\boldsymbol{n}}$ by

$$t(u) \approx \frac{d}{a}\boldsymbol{r}_0 \cdot \hat{\boldsymbol{n}} = \frac{d}{a}\frac{f^2}{\sqrt{f^2 + f'^2}}. \tag{A4}$$

On the nearly straight arms, $\boldsymbol{r}_0 \cdot \hat{\boldsymbol{n}} \approx a$, and (A4) gives $t \approx d$. At the apex, $u = 3\pi/4$, $f' = 0$ and $f = 2^{1/2-1/p}\,a$ for $a = b$, and the substrate is $2^{1/2-1/p} \approx 1.32$ times as thick as on the arms for $p = 10$. We therefore generate the layers by an offset along $\hat{\boldsymbol{n}}$,

$$\boldsymbol{r}(u, v) = \boldsymbol{r}_0(u) + (v - 1)a\hat{\boldsymbol{n}}(u), \tag{A5}$$

$$\hat{\boldsymbol{n}}(u) = \frac{(y_0{}', -x_0{}')}{|\boldsymbol{r}_0{}'|}, \qquad |\boldsymbol{r}_0{}'| = \sqrt{f^2 + f'^2}, \tag{A6}$$

where $\boldsymbol{r}_0 = (x_0, y_0)$. Each layer $v$ is a parallel curve of the sheet at the depth $(1 - v)a$, and the ground, $v = 1 - d/a$, lies at the constant distance $d$ below the sheet.

The partial derivatives of (A5) require $f'$ and $f''$. Both follow from differentiating (A2).

With the unit tangent $\hat{\boldsymbol{t}} = \boldsymbol{r}_0{}'/|\boldsymbol{r}_0{}'|$, the normal (A6) turns along the contour at a rate set by the curvature $\kappa$,

$$\frac{d\hat{\boldsymbol{n}}}{du} = \kappa|\boldsymbol{r}_0{}'|\hat{\boldsymbol{t}}, \qquad \kappa = \frac{f^2 + 2f'^2 - ff''}{(f^2 + f'^2)^{3/2}}. \tag{A7}$$

Differentiating (A5) with respect to $u$ and $v$, with the depth $\rho = (1 - v)a$ below the sheet, gives

$$\frac{\partial \boldsymbol{r}}{\partial u} = |\boldsymbol{r}_0{}'|(1 - \rho\kappa)\hat{\boldsymbol{t}}, \qquad \frac{\partial \boldsymbol{r}}{\partial v} = a\hat{\boldsymbol{n}}. \tag{A8}$$

The line element and the Jacobian of the mapping $(u, v) \rightarrow (x, y)$ that replace those of Part I follow from (A8),

$$\left|\frac{\partial \boldsymbol{r}}{\partial u}\right| = |\boldsymbol{r}_0{}'|(1 - \rho\kappa), \qquad \frac{\partial(x, y)}{\partial(u, v)} = -a|\boldsymbol{r}_0{}'|(1 - \rho\kappa). \tag{A9}$$

In Part I, the logarithmic part of each self term is integrated in closed form over the straight segment, or the straight-edged quadrilateral of a dielectric cell, spanned by the corner points of the cell, and the remaining integral is evaluated numerically with the line element or the absolute value of the Jacobian. Both steps use only points of the layer and its line element or Jacobian, so they remain valid for the layers (A5) with (A9).

### *B. Self Terms of the Impedance Matrix*

With one pulse basis function per cell and Galerkin testing normalized by the cell length $L_m$, the self term of a sheet or ground cell $m$ is the double integral of the two-dimensional Green’s function over the cell, with $R = |\boldsymbol{r}(u) - \boldsymbol{r}(u')|$ and the line element $J(u) = |\partial \boldsymbol{r}/\partial u|$ of (A9),

$$Z_{mm} = \frac{\eta_0 k}{4L_m} \iint H_0^{(2)}(kR)J(u)J(u')du\,du'. \tag{A10}$$

For a dielectric cell, the line integrals become area integrals with the absolute value of the Jacobian of (A9), and $L_m$ becomes the cell area. In Part I, the Hankel function in these integrals is replaced by its small-argument form (5).

The imaginary part of (5) reproduces the leading term of $-Y_0$, but its real part is 1 and drops the term $-x^2/4$ of $J_0$. The real part of the self term is therefore too large. For a straight cell of length $\Delta$, the mean of $R^2$ over the cell is $\Delta^2/6$, and the relative error is

$$\frac{\delta \mathrm{Re} Z_{mm}}{\mathrm{Re} Z_{mm}} \approx \frac{k^2\langle R^2 \rangle}{4} = \frac{(k\Delta)^2}{24}. \tag{A11}$$

The exact real part represents the radiation resistance of a single cell current in free space, and for a bound surface wave the self and mutual contributions to the radiated power largely cancel. The excess is not balanced by the mutual terms and acts as a spurious resistance $\delta R_{mm}$ in series with every cell. In a lossless model it dissipates the power $\Sigma_m\, \delta R_{mm}|I_m|^2 L_m/2$ for the pulse amplitudes $I_m$, and the strong surface-wave currents of a transporting design make this power a large fraction of the incident power. We therefore add the difference between the complete Hankel function and its small-argument form to the small-argument self terms of Part I (the double integrals (A10) evaluated with (5)),

$$Z_{mm} = Z_{mm}^{Part\ I} + \frac{\eta_0 k}{4L_m} \iint D(kR)J(u)J(u')du\,du', \tag{A12}$$

$$D(x) = H_0^{(2)}(x) - 1 + j\frac{2}{\pi}\ln\left(\frac{\gamma x}{2}\right). \tag{A13}$$

The logarithmic singularities cancel in $D(x)$, and $D(x)$ is continuous and is zero at $x = 0$. The correction in (A12) is therefore integrated by Gauss–Legendre quadrature, with 24 points per sheet or ground cell and $8 \times 8$ points per dielectric cell, while the analytic part of the self terms of Part I is kept.

To show the effect of the correction, we solve the optimized lossless sheet of Section III-C twice, with the same matrices except for the self terms. With the complete Hankel function, the power that flows in through the blue dashed line of Fig. 9 and the net power that flows out through the rest of the boundary are both 1.000 $P_{\text{in}}$. With the small-argument form, 0.977 $P_{\text{in}}$ flows in, but only 0.470 $P_{\text{in}}$ flows out, although the model is lossless. The missing 0.507 $P_{\text{in}}$ is dissipated in the spurious resistances, and the output-window efficiency drops from 86.4% to 41.7%. On the line $2\lambda_0$ in front of the output arm, the solution with the complete Hankel function follows the full-wave field of the lossless printed board of Fig. 14(b), whereas the small-argument solution is lower over nearly the whole output window.

## ACKNOWLEDGMENT

This work was supported by the National Science Foundation under Grant 2247287. The authors thank the Defence Science and Technology Group, Australia, for the fabrication of the boards and the use of its measurement facilities, and J. C. Stewart for advice on building the near-field scanner.

Claude (Anthropic) and ChatGPT (OpenAI) were used to generate Fig. 1 and to assist with the rendering of Fig. 20(d), the writing, and the derivations in Appendices A and B. The measured data, including the field shown in Fig. 20(d), were not generated or altered by AI. The authors carried out the research, verified all AI-assisted content, and take full responsibility for this article.